\documentclass[acmsmall,screen]{acmart}

\usepackage[capitalise, noabbrev, nameinlink]{cleveref}
\usepackage{enumitem}
\usepackage[dvipsnames]{xcolor}
\usepackage{graphicx}
\usepackage{tikz}
\usepackage{amsmath} % no amssymb because acmart already defines the same symbols
\usepackage{amsthm}
\usepackage{xspace}
\usepackage{xcolor}
\usepackage{fvextra}
\usepackage{cleveref}

\DeclareUnicodeCharacter{03C0}{\ensuremath{\pi}}
\DeclareUnicodeCharacter{222A}{\ensuremath{\cup}}

\definecolor{labelColor}{RGB}{177, 74, 255}
\newcommand*{\uilabel}[1]{%
  \protect\tikz[baseline={([yshift=-0.05em]char.base)}]{%
    \node[shape=circle, fill=labelColor, text=white, font=\sffamily\footnotesize\bfseries, inner sep=1pt, minimum size=1.1em] (char) {#1};%
  }%
}

\definecolor{redClr}{RGB}{231, 0, 0}
\newcommand*{\redlabel}[1]{%
  \protect\tikz[baseline={([yshift=-0.05em]char.base)}]{%
    \node[shape=circle, fill=redClr, text=white, font=\sffamily\footnotesize\bfseries, inner sep=1pt, minimum size=1.1em] (char) {#1};%
  }%
}

\definecolor{blueClr}{HTML}{6F9AFF}
\newcommand*{\bluelabel}[1]{%
  \protect\tikz[baseline={([yshift=-0.05em]char.base)}]{%
    \node[shape=circle, fill=blueClr, text=white, font=\sffamily\footnotesize\bfseries, inner sep=1pt, minimum size=1.1em] (char) {#1};%
  }%
}

\definecolor{greenClr}{HTML}{5DC058}
\newcommand*{\greenlabel}[1]{%
  \protect\tikz[baseline={([yshift=-0.05em]char.base)}]{%
    \node[shape=circle, fill=greenClr, text=white, font=\sffamily\footnotesize\bfseries, inner sep=1pt, minimum size=1.1em] (char) {#1};%
  }%
}

\newcommand*{\Ghost}{\textsc{Ghost}\xspace}

\newcommand*{\Ender}{Ender\xspace}

\newcommand*{\seg}[1]{\overline{#1}}
\newcommand*{\bet}[3]{#2 \in \seg{#1#3}}

\makeatletter
\newcommand{\DSLlabel}[1]{%
  \begingroup
  \edef\@currentlabel{\arabic{FancyVerbLine}}%
  \label{dsl:#1}%
  \endgroup
}
\makeatother

\definecolor{dslKeyword}{HTML}{0000FF}  % keywords (section headers)  8.59:1
\definecolor{dslVariable}{HTML}{AF00DB} % points and other objects     5.46:1
\definecolor{dslFunction}{HTML}{00804F} % reasons                     5.00:1
\definecolor{dslType}{HTML}{A31515}     % statements                  7.85:1
\definecolor{dslString}{HTML}{6B7280}   % title string                4.83:1
\definecolor{dslComment}{HTML}{6B7280}  % comments (italic)           4.83:1
\newcommand*{\dslKw}[1]{\textcolor{dslKeyword}{#1}}
\newcommand*{\dslPt}[1]{\textcolor{dslVariable}{#1}}
\newcommand*{\dslObj}[1]{\textcolor{dslVariable}{#1}}
\newcommand*{\dslId}[1]{#1} % step / premise IDs stay black
\newcommand*{\dslRsn}[1]{\textcolor{dslFunction}{#1}}
\newcommand*{\dslSt}[1]{\textcolor{dslType}{#1}}
\newcommand*{\dslEx}[1]{\textcolor{dslString}{#1}}

\DefineVerbatimEnvironment{promptblock}{Verbatim}{frame=single,framesep=6pt,breaklines=true,breakanywhere=true,fontsize=\footnotesize}

\AtBeginDocument{%
  }

\setcopyright{acmlicensed}
\copyrightyear{2018}
\acmYear{2018}
\acmDOI{XXXXXXX.XXXXXXX}

\acmJournal{JDS}
\acmVolume{37}
\acmNumber{4}
\acmArticle{111}
\acmMonth{8}

\tikzset{out/.style={draw, rectangle, rounded corners, minimum width=2.5cm, minimum height=1cm, fill=orange!20}}
\begin{document}

\title{\Ghost: A Formal DSL for Secondary School Geometric Proof}

\author{Hwei-Shin Harriman}
\email{harriman@cmu.edu}
\orcid{0000-0002-3746-4808}
\affiliation{%
  \institution{Carnegie Mellon University}
  \city{Pittsburgh}
  \state{PA}
  \country{USA}
}

\author{Quyen Tran}
\email{quyentran\_2027@depauw.edu}
\orcid{0009-0004-1910-4253}
\affiliation{%
  \institution{DePauw University}
  \city{Greencastle}
  \state{IN}
  \country{USA}
}

\author{Sam Estep}
\email{estep@cmu.edu}
\orcid{0000-0002-7107-7043}
\affiliation{%
  \institution{Carnegie Mellon University}
  \city{Pittsburgh}
  \country{USA}
}

\author{Sally Lee}
\email{slee2@olin.edu}
% \orcid{}
\affiliation{%
  \institution{Franklin W. Olin College of Engineering}
  \city{Needham}
  \state{MA}
  \country{USA}
}

\author{Dominik Moritz}
\orcid{0000-0002-3110-1053}
\affiliation{%
  \institution{Carnegie Mellon University}
  \city{Pittsburgh}
  \country{USA}
}
\email{domoritz@cmu.edu}

\author{Joshua Sunshine}
\affiliation{%
 \institution{Carnegie Mellon University}
 \city{Pittsburgh}
 \country{USA}}
 \email{sunshine@cs.cmu.edu}
 \orcid{0000-0002-9672-5297}

\renewcommand{\shortauthors}{Harriman et al.}
%%
%% Article type: Research, Review, Discussion, Invited or Position
\acmArticleType{Review}
%%
%% Links to code and data
%%
%% Authors' contribution
% \acmContributions{}
%%
%% Sometimes the addresses are too long to fit on the page.  In this
%% case uncomment the lines below and fill them accordingly.
%%
%% \authorsaddresses{Corresponding author: Ben Trovato,
%% \href{mailto:trovato@corporation.com}{trovato@corporation.com};
%% Institute for Clarity in Documentation, P.O. Box 1212, Dublin,
%% Ohio, USA, 43017-6221}

  % Many of the challenges that students face in proof can be addressed with high-quality feedback that directs attention and connects outcomes to underlying principles~\cite{kluger1996effects,narciss2013designing}. In the classroom, teachers are expected to provide personal feedback to students and correct their errors quickly. Students in the same class can also demonstrate different levels of understanding~\cite{ramandaniinvestigating}, making it difficult to attend to each student's current skill simultaneously. 

% Students aren’t learning it. “Difficult” is weaker than “not being learned.” You already cite Senk (1985). As I recall, she found that only a minority of students who finished a proof-based geometry course reached mastery; verify the figures. A concrete number makes this an unsolved problem, not just a hard one. Add more recent evidence too (e.g., Healy and Hoyles), since your newest citation here is from 2009.
% The strong point of the ITS argument which applies more broadly tis that feedback is often based on comparing student solutions to reference solutions. This is a major limitation of both teacher-based solutions and e-learning platforms and something we solve. Focus on that argument and cut some of the rest.
\begin{abstract}
Deductive proof is foundational to formal reasoning across mathematics and computer science, yet most students see it only once---in secondary-school geometry---and fail to understand it. While software could offer step-by-step guidance, existing tools either demand expert-authored solution trees for every problem, force low-level axiomatic reasoning misaligned with classroom conventions, or tightly couple logical verification to fixed visual coordinates. We introduce \Ghost, a system that represents, verifies, and renders secondary school geometric proofs in an interactive, web-based format. \Ghost features two novel components: a human-readable Domain-Specific Language (DSL) that captures partial and complete proof states tied to visual diagram annotations, and a coordinate-free checker built around secondary school rules. We evaluate expressiveness by automatically converting all supported proofs from a standard secondary school textbook into \Ghost's interactive format, and we verify the checker in Rocq by proving its soundness: any step accepted by the checker is guaranteed to follow validly from its premises under formal Euclidean semantics. Our approach yields a scalable, classroom-aligned representation for interactive geometric proof.
\end{abstract}

\begin{teaserfigure}
\centering
\includegraphics[width=\linewidth]{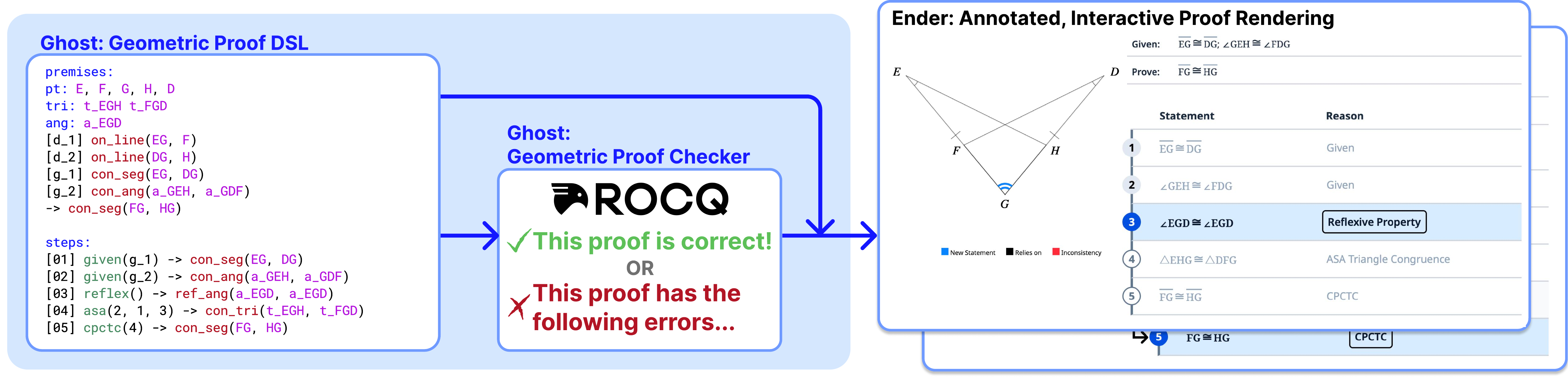}
\caption{\Ghost is a system to represent and check secondary school-level geometric proofs. A domain-specific language (DSL) captures the proof state, while a formally verified
checker validates its completeness and correctness. The DSL and checker output also
feed into an existing interactive visualizer, creating the technical foundation for a
scalable problem and feedback system spanning hundreds of geometric proofs.} 
\label{fig:teaser}
\end{teaserfigure}

\maketitle

\section{Introduction}\label{sec:intro}

Proof is the method by which we separate conjecture from fact, serving as a cornerstone of formal reasoning across mathematics, hardware engineering, formal verification, and computer science.  Despite its central role in these technical fields, secondary school geometry remains the primary---and often only---venue where students are formally exposed to proof construction. Compared to other types of proof, geometric proof is considered a relatively approachable, self-contained introduction to formal deductive reasoning~\cite{wu1996role}. Indeed, it has its advantages, including requiring only basic proving methods, relying on a small set of axioms, and having a well-established visual component to ground reasoning.

Despite this approachable reputation, empirical research reveals that students struggle tremendously with geometric proof, and the vast majority fail to master it \cite{stylianou2009teaching, usiskin_van_1982}. In a study of 99 classrooms across the United States, \citet{senk_how_1985} found that only 30\% of students in full-year geometry courses could produce acceptable solutions to proofs. Students exhibit widespread difficulties across every phase of the proof process, frequently misapplying geometric reasons, misinterpreting diagrammatic scale, or mismanaging variable naming~\cite{stylianou2009teaching, usiskin_van_1982, senk_how_1985}. Overcoming such multifaceted procedural and conceptual errors requires sustained, corrective engagement, as empirical evidence indicates that the total number of practice opportunities serves as the strongest predictor of mastery~\cite{koedinger2023astonishing}. Maximizing the volume of active practice a student can complete within fixed instructional time is therefore essential for accelerating learning. The learning sciences community primarily achieves this by deploying software tools that provide immediate, actionable feedback, allowing learners to identify and correct their mistakes.

Delivering immediate, automated feedback for proofs, however, remains challenging. Existing geometric proof tutoring systems still heavily rely on domain experts to define admissible solutions and author messages~\cite{tessier2017etude,anderson1985geometry,agentgeom,koedinger1990abstract,leduc2016qed-tutrix}. This dependency causes a scaling bottleneck, because unlike numeric or multiple-choice exercises, even brief proof problems have multiple distinct, valid solution paths~\cite{herbst2002engaging}. To author a single problem, experts must exhaustively enumerate valid solution trees, anticipate student errors, and pre-script feedback for each error state. While some geometry tutors incorporate Automatic Theorem Provers (ATPs) to alleviate this authoring burden, these provers are typically limited to either providing binary feedback~\cite{botana2015geogebraart} or generating a full solution tree for the proof~\cite{font2020automating,matsuda2004gramy}. 

One method to reduce the scaling bottleneck for feedback is to leverage an Interactive Theorem Prover (ITP). Unlike ATPs, which operate as black boxes and provide binary output, ITPs can dynamically evaluate intermediate steps and partial proofs without requiring a complete solution key in advance. General-purpose ITPs (such as Rocq or Lean), however, operate at a level of logical rigor that requires specialized undergraduate training~\cite{henz2011teaching}, rendering them inaccessible to secondary schoolers without higher-level representations that hide these formal details~\cite{minh2025proof}. Furthermore, secondary school geometry relies heavily on domain-specific conventions, implicit diagrammatic assumptions, and a curated vocabulary of theorems. Although some geometry formalizations using various ITPs exist~\cite{geocoq, song2025leangeo}, to the best of our knowledge none are designed to match these conventions.

Our solution, \Ghost (illustrated in \cref{fig:teaser}), is a new system that represents and verifies geometric proofs specifically at the secondary school level. It adheres to six system design requirements: (1) it expresses symbolic secondary school geometry proofs, (2) it is conceptually aligned with the expectations of secondary school geometric proof, (3) its output can be automatically verified, (4) it produces a visual output showing the logical status of geometric proofs, (5) it supports partial proofs, and (6) it provides feedback on error. \Ghost combines a Domain-Specific Language (DSL) with a proof checker. The DSL provides a human-readable format that captures complete, partial, or incorrect proof states, encoding visible geometric objects, premises, goals, and student-applied steps. The DSL interfaces directly with an interactive proof rendering engine~\cite{harriman2026endervlhcc}, while the proof checker evaluates the DSL input to return diagnostic feedback in terms of secondary school geometric rules.

To evaluate \Ghost, we extracted a representative set of 99 proofs from a standard secondary school geometry textbook~\cite{holtgeometry} and converted them into our DSL format, demonstrating that \Ghost is both expressive and conceptually aligned with the standards of secondary school geometry. We also formally verified the checker's soundness and non-vacuity. Together, \Ghost can be used to easily convert, check, and render geometric proofs and can be adopted or built upon by future e-learning systems. 

The rest of the paper is outlined as follows: in \cref{sec:example}, we discuss a motivating example to introduce the assumptions and standards of secondary school geometric proofs. \cref{sec:background} introduces relevant literature and related work, which motivates our system design requirements in \cref{sec:reqs} and subsequently our system design \cref{sec:system}. In \cref{sec:eval}, we describe our checker's formalization and results from the textbook extraction. Lastly, in \cref{sec:conclusion} we discuss opportunities for future research.

\section{Example Proof}\label{sec:example}
\begin{figure}[t!]
\centering
\includegraphics[width=\linewidth]{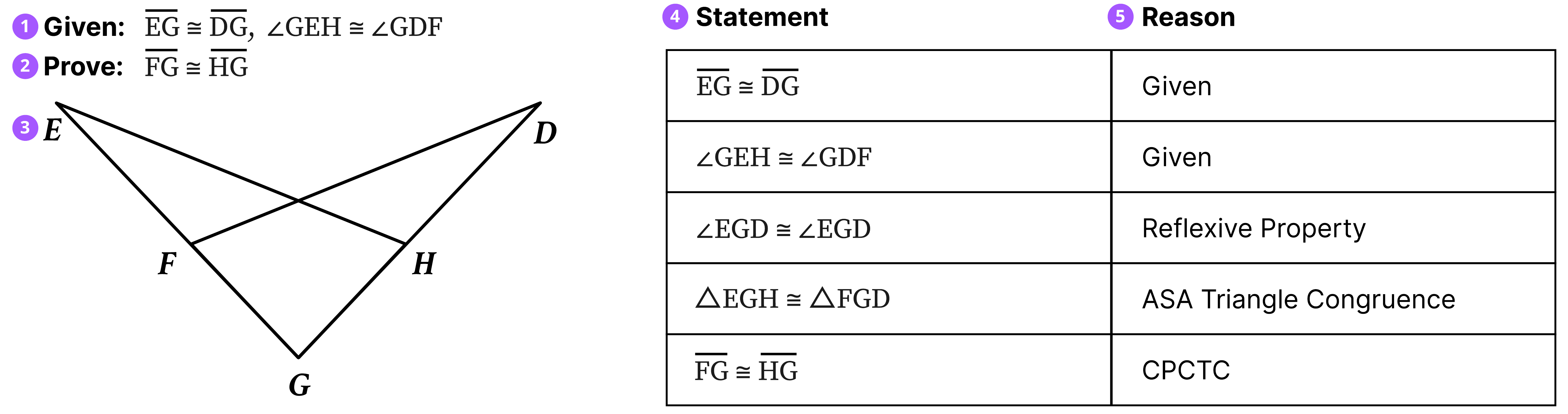}
\caption{Standard components of a completed two-column geometric proof. The problem specification is made up of~\protect\uilabel{1} the premises,~\protect\uilabel{2} the goal to prove, and~\protect\uilabel{3} the accompanying diagram showing a configuration of the geometry. On the right, the two-column proof shows a series of~\protect\uilabel{4} statements and~\protect\uilabel{5} justifying reasons.} 
\label{fig:example}
\end{figure}

\cref{fig:example} illustrates a standard secondary school geometric proof. While the two-column layout and specific rule names (such as CPCTC) follow United States classroom conventions, the underlying deductive structure—pairing step-by-step symbolic statements with high-level geometric reasons while relying on implicit diagrammatic properties—is standard across secondary curricula in the US, East Asia, Australia, and parts of Canada. The problem specification on the left consists of the \emph{givens}~\uilabel{1} which state the initial geometric premises; the \emph{prove} statement~\uilabel{2}, which specifies the goal to be derive; and a \emph{diagram}~\uilabel{3}, depicting the geometric configuration.  The completed proof on the right consists of a sequence of steps, where each deduced \emph{statement}~\uilabel{4} is justified by a corresponding geometric \emph{reason}~\uilabel{5} (a definition, postulate, or theorem).

The proof follows a standard deductive pattern, establishing that two triangles are congruent (i.e., have the same shape and size, denoted by ``$\cong$'') in order to deduce a relationship between their parts. Steps 1 and 2 restate the written premises ($\seg{EG} \cong \seg{DG}$ and $\angle GEH \cong \angle GDF$), justified simply as ``Given.'' To apply a triangle congruence theorem, the student must visually observe from the diagram that $\triangle EGH$ and $\triangle FGD$ overlap and share an angle at vertex $G$; Step 3 introduces this shared angle ($\angle EGD \cong \angle EGD$) via the Reflexive Property of Congruence. Step 4 combines Steps 1--3 to conclude that $\triangle EGH \cong \triangle FGD$ by Angle-Side-Angle (ASA) congruence, which requires two pairs of congruent angles and their included sides. Finally, Step 5 applies ``Corresponding Parts of Congruent Triangles are Congruent'' (CPCTC) to deduce from Step 4 that the corresponding sides $\seg{FG}$ and $\seg{HG}$ are congruent, matching the goal.

Crucially, even this five-step proof relies on several unstated conventions and diagrammatic assumptions that distinguish secondary school geometry from formal axiomatic proof:
\begin{itemize}
    \item \textbf{Implicit diagrammatic topology:} The written premises do not state that the figure is planar and non-degenerate, nor do they state that point $F$ lies on $\seg{EG}$ and point $H$ lies on $\seg{DG}$. These collinearities are shown \emph{only} in the diagram, yet they are required for $\angle EGD$ in Step 3 to serve as an interior angle of both $\triangle EGH$ ($\angle EGH$) and $\triangle FGD$ ($\angle DGF$) in Step 4.
    \item \textbf{Implicit step dependencies:} Although Step 4 relies on Steps 1--3 and Step 5 relies on Step 4, standard two-column proofs state only the rule name (e.g., ``ASA'') without explicitly citing which prior steps satisfy its hypotheses.
    \item \textbf{Flexible naming conventions:} In Step 4, the congruence is written as $\triangle EGH \cong \triangle FGD$ rather than in strict vertex-correspondence order ($\triangle EGH \cong \triangle DGF$, where $E \leftrightarrow D$, $G \leftrightarrow G$, and $H \leftrightarrow F$). Secondary school conventions frequently permit such naming flexibility, expecting Step 5 (CPCTC) to recover the true correspondence from the geometry established in Step 4.
\end{itemize}

\section{Background and Related Work}\label{sec:background}
In this section, we review the foundational concepts surrounding visual diagrams, educational proof assistants, and automated deduction tools in secondary mathematics. This background provides the necessary context to introduce and motivate our six core system design requirements in \cref{sec:reqs}.

\subsection{Visual component of geometric proof}\label{sec:back-visual}
Geometric figures are a standard inclusion in secondary school geometry, serving functions that extend beyond mere visual aid. As shown in \cref{sec:example}, some necessary low-level properties---such as intersection, betweenness, and collinearity---are encoded only within the diagram~\cite{laborde2005hidden}. In order to solve the proof, students must learn to coordinate between the diagram and the textual proof, but a common pitfall is to assume that the diagram is drawn to scale and try to derive higher-level statements like congruence directly from the diagram~\cite{mccrone2004assessing,cirillo2019addressing}.

Beyond problem specification, diagrams play a vital cognitive and pedagogical role in proof instruction. Teachers frequently rely on visual scaffolds drawn directly onto figures to illustrate concepts, offer hints, and track established facts~\cite{harriman2026teaching}. When digital proof interfaces fail to support these visual bookkeeping mechanisms, students tend to use the software solely for initial planning before reverting to traditional pen-and-paper to complete their work~\cite{komatsu2020interplay}. 

Despite the centrality of figures, current proof checking architectures struggle to integrate visual diagrams with symbolic verification logic. Existing digital proof environments generally fall into two extremes: either they bind proof logic directly to numerical coordinate geometry (e.g., GeoGebra~\cite{geogebra}) or they sever the visual diagram from symbolic proof checking altogether. Relying on underlying coordinate values makes proof verification fragile to diagram manipulation and reinforces student over-reliance on visual scale. \Ender~\cite{harriman2026endervlhcc} is one example of a digital proof interface that visually differentiates between established and unknown statements. It supports students' proof comprehension by showing a navigable timeline of a proof, annotating both established and incorrect information at each step. We adopt the \Ender visualization style so that any \Ghost DSL file can be visually represented with a design that has already been validated with students.

\subsection{Proof assistants for education}\label{sec:back-prover-edu}

Interactive Theorem Provers (ITPs) verify formal proofs written in dedicated, highly expressive languages rooted in higher-order logic or dependent type theory, continuously displaying the active proof state as deductions are made. Despite their logical rigor, standard ITPs face significant adoption barriers in educational settings. \citet{hanna2021opening} observe that formal proof assistants have limited adoption in undergraduate curricula and lack strong empirical evidence demonstrating improved student learning outcomes. Studies also reveal inconsistent transferability of ITP-based proof skills to traditional pen-and-paper mathematical reasoning~\cite{hanna2021opening, minh2025proof,bohne2018learning}.

A primary source of this friction is syntactic and notational complexity. Traditional ITPs require specialized instruction and programming experience even at the undergraduate level~\cite{henz2011teaching}, placing them well beyond the expectations of secondary school curricula. To be effective in classrooms, digital proof interfaces should closely mirror the standard layout and notation students use on paper~\cite{kerjean2022utilisation}, which requires introducing higher-level abstraction layers over the underlying prover. While \citet{tran2025lean} developed a controlled natural language layer over Lean to make ITPs accessible to secondary schoolers, their system focuses on arithmetic, algebraic, and number theory proofs rather than geometry. \citet{harriman2026teaching} found that verification quirks in existing proof education tools can compel students to follow prescribed reasoning paths and state seemingly pedantic intermediate steps. Such mismatches between a checker's internal encoding and a teacher's classroom expectations are sources of confusion for students. Similarly, existing geometry formalizations such as GeoCoq~\cite{geocoq} or LeanGeo~\cite{song2025leangeo} build from foundational axioms and require explicit formal proofs for low-level topological properties and non-degeneracy conditions (e.g., proving vertices are non-collinear to establish a valid triangle) that secondary school geometry curricula deliberately abstract away.

Taken together, these limitations indicate that existing ITPs are not directly suitable for classroom proof education. To address this gap, \citet{keenan2024learner} investigated how to make proof assistants more suitable for classroom instruction and synthesized their findings into design requirements for proof assistants. Some of these include: emulating written proof conventions, providing actionable diagnostic feedback, and preventing guessing or mechanical automation. Inspired by their framework, our design requirements for \Ghost adapt and extend these principles to secondary school geometry.

\subsection{Use of theorem provers in geometry}\label{sec:back-prover-geo}

In addition to developing geometry-specific libraries of theorems within ITPs, another method to lower the barrier to entry for geometry proof assistants is to entirely abstract away the code and have students fill out proofs via a dedicated user interface~\cite{tessier2017etude}. Some of these systems have developed customized ATPs for secondary school geometry, such as \textsc{QED-Tutrix}~\cite{font2020automating} and the GRAMY prover~\cite{matsuda2004gramy}. Similarly, several intelligent tutoring systems use automatic deduction to construct full internal solution trees~\cite{matsuda2004gramy, leduc2016qed-tutrix, baghera}. However, these systems use these solution trees to deliver binary correctness checks, still relying on the expert to determine when and how to present explanatory feedback~\cite{tessier2017etude}. Because these tutors evaluate only the formal logical argument in isolation, they are unable to address misconceptions tied to the visual diagram unless specifically anticipated by an author.

ATPs have also been incorporated into Dynamic Geometry Environments (DGEs) such as GeoGebra~\cite{geogebra}, Java Geometry Expert~\cite{ye2008introduction,ye2010visually}, and OK Geometry~\cite{magajna-okgeometry}. These environments primarily allow users to construct geometric figures using a digital canvas and various tools (e.g., move, pen, ruler, compass). The purpose of the ATP is to verify that a given construction upholds a desired property by checking it against various methods. Although these methods are powerful and thorough, many rely on the construction being drawn to scale. Furthermore, these systems only report whether the proof holds in all cases, some cases, or is unprovable. While this feedback could help students test hypotheses, the lack of dedicated workspace for proof where students receive step-by-step feedback limits its use in educational contexts~\cite{harriman2026teaching}.

\subsection{Gaps in the Literature}\label{sec:gaps}
Existing proof environments fall short of supporting scalable, classroom-aligned geometry practice in three ways: they either tie diagram verification to fragile coordinate values or sever figures from symbolic checking (\cref{sec:back-visual}); expose students to the steep notation and axiomatic detail of traditional proof assistants (\cref{sec:back-prover-edu}); or rely on ATPs and pre-authored solution trees that restrict feedback to binary checks (\cref{sec:back-prover-geo}). We translate these three gaps into six core design requirements in \cref{sec:reqs}, guiding \Ghost's combination of a secondary school-aligned DSL and an ITP-backed proof checker that delivers step-level diagnostic feedback without scripted error trees.

\section{Design Requirements}\label{sec:reqs}

Designing a proof assistant for secondary school geometry requires bridging the three gaps identified in \cref{sec:background}---fragile coordinate coupling, steep ITP notation and axiomatic detours, and ATP solution-tree bottlenecks---whose consequences fall directly on two key stakeholders. For \emph{students}, coordinate-bound tools reinforce visual-scale misconceptions, unfamiliar ITP conventions obscure classroom reasoning, and binary ATP feedback stalls incremental problem solving. For \emph{teachers and curriculum authors}, reliance on pre-scripted solution trees creates a prohibitive authoring bottleneck, while mismatches between tool rules and classroom norms impede adoption. Addressing both sets of stakeholder barriers yields six generalizable design requirements for educational geometric proof systems, which we formalize below before detailing \Ghost's design (\cref{sec:system}) and evaluation (\cref{sec:eval}).

\begin{enumerate}[label=\textbf{DR\arabic*}]
\item\label{dr:expressiveness} \textbf{Expressiveness}.  To support sustained curriculum-wide practice rather than narrow toy exercises, a proof representation must span the core deductive topics taught in secondary geometry, including line and angle relationships, triangle congruence and similarity, quadrilaterals, and circles. Scoping this representation to forward-chaining symbolic deductions captures the central deductive reasoning of secondary school proof without conflating it with general-purpose computer algebra or open-ended geometric construction search.

\item\label{dr:alignment} \textbf{Conceptual alignment}. For a proof assistant to succeed in secondary classrooms, it must bridge the gap between formal verification tools and classroom practice (\cref{sec:back-prover-edu}): students need to focus on geometric reasoning rather than unfamiliar coding syntax or low-level axiomatic detours, and teachers need software that mirrors the conventions they teach on paper rather than rejecting valid student shortcuts~\cite{keenan2024learner,harriman2026teaching}. Green and Petre's Cognitive Dimensions of Notations framework~\cite{green1996usability} captures this requirement as \emph{closeness of mapping}---how directly a representation corresponds to the user's domain conventions and mental model. Maintaining high closeness of mapping in secondary school geometry requires restricting deductions to the finite vocabulary of statements and theorems taught in class, accommodating standard naming flexibilities, and separating written premises from implicit diagrammatic topology (such as collinearity and betweenness) so visual facts need not be proved from low-level axioms.

\item\label{dr:checkable} \textbf{Automatically checkable.} Mastering proof requires repeated practice opportunities~\cite{koedinger2023astonishing}, yet even brief geometric proofs admit multiple valid solution paths~\cite{herbst2002engaging}. Existing tutoring systems create a severe authoring bottleneck for teachers and developers because domain experts must pre-script valid solution trees and anticipated error states for every problem. To enable scalable problem authoring and rapid instructional iteration, the system must verify student deductions automatically against formal geometric rules without relying on human-authored solution keys.

\item\label{dr:visual} \textbf{Interactive visual rendering and coordinate independence.} Diagrams are central to geometric reasoning, yet existing tools either sever the diagram from symbolic proof checking---pushing students back to pen-and-paper bookkeeping~\cite{komatsu2020interplay}---or tie verification to numerical coordinates, reinforcing the misconception that visual scale (``it looks true'') constitutes valid proof~\cite{cirillo2019addressing,mccrone2004assessing}. Because secondary schoolers also lack programming background, the system must render proof states as accessible, interactive visual walkthroughs~\cite{harriman2026endervlhcc} while keeping proof checking strictly independent of diagram coordinates so figures can be rescaled or distorted without affecting logical validity.

\item\label{dr:partial} \textbf{Supports partial proofs.} Students rarely construct a complete proof from start to finish in a single pass; instead, they build arguments incrementally---writing a target conclusion before identifying its justifying theorem, working backward from the goal, or filling in missing steps in partially worked classroom exercises. A system that validates only complete proofs cannot support learners during active problem solving. The proof representation must therefore allow parts of a proof---such as uncompleted steps or empty reason, dependency, or conclusion fields---to remain blank while still permitting verification of the completed portions.

\item\label{dr:feedback} \textbf{Provides feedback.} Binary correctness verdicts---typical of ATP-based geometry tools---inform students that an argument failed without indicating \emph{where} or \emph{why}, encouraging unreflective guessing~\cite{keenan2024learner}. Effective formative feedback must distinguish syntactic or structural mistakes from invalid geometric inferences, pinpoint the earliest unsupported step, and trace how an upstream error invalidates subsequent steps that depend on it.
\end{enumerate}

\section{System Design}\label{sec:system}
To satisfy these design requirements, every layer of \Ghost is designed to be \textbf{expressive} (\ref{dr:expressiveness}) and \textbf{conceptually aligned} (\ref{dr:alignment}) with secondary school geometry. We begin by introducing our DSL, which captures both complete and \textbf{partially complete} proof states (\ref{dr:partial}) in a unified, human-readable format. \Ghost then passes this shared representation to a Rocq proof checker—which \textbf{automatically validates} proofs (\ref{dr:checkable}) and produces step-by-step \textbf{diagnostic feedback} (\ref{dr:feedback})—as well as a renderer that yields web-based, \textbf{interactive walkthroughs} in the \Ender format (\ref{dr:visual}).

\subsection{Domain-Specific Language}\label{sec:sys-dsl}

\begingroup\setlength{\intextsep}{6pt}
\begin{figure}[t!]
\small
\centering
\[
\begin{array}{rcl}
\mathsf{file} &::=& \mathsf{title}^{?}\ \texttt{premises:}\ \mathsf{points}\
                    (\mathsf{decl}\mid\mathsf{premise})^*\ \mathsf{goal}\
                    \texttt{steps:}\ \mathsf{step}^* \\
\mathsf{title} &::=& \texttt{title:}\ \textit{quoted string} \\
\mathsf{points} &::=& \texttt{pt:}\ \mathsf{placement}\,(\texttt{,}\ \mathsf{placement})^* \\
\mathsf{placement} &::=& p\ \texttt{(}x\texttt{,}y\,(\texttt{,}\ \mathit{offset})^{?}\texttt{)} \\
\mathsf{decl} &::=& \texttt{seg:}\ s^+ \mid \texttt{ang:}\ a^+ \mid \texttt{tri:}\ t^+
                     \mid \texttt{quad:}\ q^+ \mid \texttt{circ:}\ c^+ \mid \texttt{arc:}\ r^+
\end{array}
\]
\[
\begin{array}{rcll}
p &::=& A \mid B \mid \cdots \mid Z & \text{point} \\
s &::=& p_1p_2 & \text{segment} \\
a &::=& \texttt{a\_} p_1p_2p_3  & \text{angle} \\
t &::=& \texttt{t\_} p_1p_2p_3 & \text{triangle} \\
q &::=& \texttt{q\_} p_1p_2p_3p_4  & \text{quadrilateral} \\
p_c & ::= & p & \text{center point} \\
p_r & ::= & p & \text{point on the circle} \\
c &::=& \texttt{c\_} p_cp_r & \text{circle} \\
r &::=& \texttt{r\_} p_cp_1p_2 & \text{minor arc}
\end{array}
\]
\[
\varphi ::= \texttt{con\_seg}(s,s)
\mid \texttt{con\_ang}(a,a)
\mid \texttt{midpt}(s,p)
\mid \texttt{para}(s,s)
\mid \texttt{con\_arc}(r,r)
\mid \cdots
\]
$\begin{array}{rcl}
\mathsf{premise} &::=& \texttt{[}i\texttt{]}\ \varphi \\
\mathsf{goal} &::=& \texttt{->}\ \varphi \\
\mathsf{step} &::=& \texttt{[}n\texttt{]}\ \rho\ \texttt{->}\ \varphi \\
\rho &::=& \texttt{given}(i) \mid \texttt{reflex()} \mid \texttt{asa}(n,n,n)
        \mid \texttt{cpctc}(n) \mid \texttt{vert\_ang}(i^{?}) \mid \cdots
\end{array}$
\vspace{-0.5\baselineskip}
\caption{\Ghost syntax. Superscripts denote the following: (\(?\)) = optional, \((*\)) = zero or more, (\(+\)) = one or more.}
\label{fig:dsl-grammar}
\end{figure}
\endgroup

\Ghost uses a domain-specific language (DSL) to represent secondary school geometry problems and proofs. To provide broad expressiveness across standard curricula (\ref{dr:expressiveness}), the language covers the geometric objects, relationships, and proof reasons needed for common arguments involving congruence, similarity, bisection, parallel and perpendicular lines, quadrilaterals, and circles. It currently does not represent proofs that depend on numerical measurements or algebraic manipulation, or constructions that introduce auxiliary geometric objects.

We give the grammar for \Ghost programs in \cref{fig:dsl-grammar}. Each program consists of a premises block—which declares the geometric objects in the problem, states the available premises, and specifies the goal—and a proof block, which records the sequence of proof steps along with each step's conclusion and justification. Below, we walk through each component using the overlapping-triangle congruence example from \cref{fig:example} before presenting the complete DSL program in \cref{fig:example-dsl}. The proof checker, proof-extraction pipeline, and mutation pipeline all operate on this same representation.

\paragraph{Geometric objects.}
Points are the primitive objects in \Ghost. Each point is identified by a single uppercase letter and declared with parameters $(x,y,\text{offset})$, where the first two specify its coordinates and the optional third parameter specifies its label position. To keep visual layout independent from symbolic validity (\ref{dr:visual}), these parameters are used only for rendering and not for proof checking, as discussed further in \cref{sec:sys-render}. Other geometric objects are identified by sequences of point names: a segment by two points, an angle by three points with the vertex in the middle, and a triangle by three points. \Ghost similarly represents quadrilaterals by their vertices, circles by a center point and a point on the circle, and arcs by the center of a circle and two endpoints on it. An arc \texttt{r\_OAB} always names the minor arc $AB$ of the circle centered at $O$. Declaring a triangle or quadrilateral also introduces the segments and angles determined by its vertices. The geometric objects in the diagram from \cref{fig:example} are represented in the DSL by the following:
\begin{Verbatim}[fontsize=\small,breaklines=true,commandchars=\\\{\}]
\dslKw{pt:} \dslPt{E} (2, 8.3, b), \dslPt{F} (4.8, 5.3, bl), \dslPt{G} (7, 3, b), \dslPt{H} (9.2, 5.3, br), \dslPt{D} (12, 8.3, b)
\dslKw{tri:} \dslObj{t_EGH} \dslObj{t_FGD}
\dslKw{ang:} \dslObj{a_EGD}
\end{Verbatim}

The \texttt{pt:} declaration introduces the five points $E$, $F$, $G$, $H$, and $D$ from \cref{fig:example}. The \texttt{tri:} declaration introduces the two triangles $\triangle EGH$ and $\triangle FGD$, automatically defining their sides and interior angles. Since $\angle EGD$ is not an interior angle of either triangle, it must be declared separately using \texttt{ang: a\_EGD}.

\paragraph{Statements.} Statements ($\varphi$ in~\cref{fig:dsl-grammar}) assert geometric facts about declared objects, capturing both properties of individual objects (such as a triangle being isosceles) and relationships between multiple objects (such as two segments being congruent). \Ghost currently defines 43 statements covering congruence and similarity relations, midpoints and bisectors, parallel and perpendicular lines, angle pairs, triangle and quadrilateral classifications, triangle centers, and circle properties. Each statement consists of a predicate followed by arguments that reference declared geometric objects, with the number and types of arguments determined by the predicate. For example, \texttt{con\_seg(AB,CD)} states that two segments are congruent, and \texttt{midpt(AB,M)} states that $M$ is the midpoint of $\seg{AB}$. Different statement forms operate on different kinds of geometric objects. Appendix~\ref{sec:semantics} provides the complete list of supported statements.

% \[
% \varphi ::= \mathsf{ConSeg}(s,s) 
% \mid \mathsf{ConAng}(a,a) 
% \mid \mathsf{Midpt}(s,p) 
% \mid \mathsf{Para}(s,s) 
% \mid \cdots
% \]

\paragraph{Reasons.} 
Reasons ($\rho$ in~\cref{fig:dsl-grammar}) justify how one statement follows from earlier statements in a proof. To align with classroom expectations rather than low-level axioms (\ref{dr:alignment}), \Ghost defines 89 reasons covering the standard definitions, postulates, and theorems of secondary school geometry. These include congruence and similarity criteria, angle theorems, midpoint and bisection properties, parallel and perpendicular line theorems, triangle and quadrilateral properties, and circle theorems. Appendix~\ref{sec:reasons} provides the complete list of supported reasons. For example, \dslRsn{given} introduces a problem premise, \dslRsn{reflex} denotes the Reflexive Property, \dslRsn{asa} denotes Angle-Side-Angle Triangle Congruence (ASA), and \dslRsn{cpctc} denotes Corresponding Parts of Congruent Triangles are Congruent (CPCTC).

\paragraph{Premises and goal.} 
Both the problem premises and the proof goal are expressed using the statements defined above. Premises specify the statements assumed to hold at the start of the proof, while the goal specifies the target statement to be proved. To maintain conceptual alignment with secondary school geometry (\ref{dr:alignment}), \Ghost separates facts stated explicitly in the problem text from low-level topological facts---such as collinearity, betweenness, and intersection---that secondary school conventions treat as visually evident from the diagram rather than requiring axiomatic proof. Written premises use labels beginning with \texttt{g\_}, while diagram premises use labels beginning with \texttt{d\_}, allowing each fact to be referenced in the proof. In our running example, the premises and goal are represented as follows:
\begin{Verbatim}[fontsize=\small,breaklines=true,commandchars=\\\{\}]
\dslId{[d_1]} \dslSt{on_line}(\dslObj{EG}, \dslPt{F})
\dslId{[d_2]} \dslSt{on_line}(\dslObj{DG}, \dslPt{H})
\dslId{[g_1]} \dslSt{con_seg}(\dslObj{EG}, \dslObj{DG})
\dslId{[g_2]} \dslSt{con_ang}(\dslObj{a_GEH}, \dslObj{a_GDF})
-> \dslSt{con_seg}(\dslObj{FG}, \dslObj{HG})
\end{Verbatim}

The diagram premises \texttt{[d\_1]} and \texttt{[d\_2]} establish that $F$ lies on $\seg{EG}$ and $H$ lies on $\seg{DG}$, respectively, establishing the collinearities needed to interpret the overlapping triangles' shared rays. The written premises \texttt{[g\_1]} and \texttt{[g\_2]} encode the explicit givens $\seg{EG} \cong \seg{DG}$ and $\angle GEH \cong \angle GDF$. Finally, the goal is introduced with \texttt{->}, followed by \texttt{con\_seg(FG,HG)}, which specifies the statement to be proved.

\paragraph{Proof steps.}
The proof block is a sequence of steps $(\varphi_1, \rho_1, D_1), \dots, (\varphi_n, \rho_n, D_n)$, where each step has the concrete syntax \texttt{[step\_num] reason(dependencies) -> statement}. Here, \texttt{step\_num} indexes the step, \texttt{reason} specifies the justification $\rho_i$, \texttt{dependencies} lists the cited premise or step identifiers $D_i$, and \texttt{statement} expresses the deduced conclusion $\varphi_i$.

The proof steps from \cref{fig:example} are represented as follows in our DSL:

\begin{Verbatim}[fontsize=\small,breaklines=true,commandchars=\\\{\}]
\dslId{[01]} \dslRsn{given}(\dslId{g_1}) -> \dslSt{con_seg}(\dslObj{EG}, \dslObj{DG})
\dslId{[02]} \dslRsn{given}(\dslId{g_2}) -> \dslSt{con_ang}(\dslObj{a_GEH}, \dslObj{a_GDF})
\dslId{[03]} \dslRsn{reflex}() -> \dslSt{ref_ang}(\dslObj{a_EGD}, \dslObj{a_EGD})
\dslId{[04]} \dslRsn{asa}(\dslId{2}, \dslId{1}, \dslId{3}) -> \dslSt{con_tri}(\dslObj{t_EGH}, \dslObj{t_FGD})
\dslId{[05]} \dslRsn{cpctc}(\dslId{4}) -> \dslSt{con_seg}(\dslObj{FG}, \dslObj{HG})
\end{Verbatim}

The proof begins by importing the two written premises: steps \texttt{[01]} and \texttt{[02]} apply \texttt{given} to \texttt{g\_1} and \texttt{g\_2} to introduce the segment congruence $\seg{EG} \cong \seg{DG}$ and angle congruence $\angle GEH \cong \angle GDF$. Step \texttt{[03]} then uses \texttt{reflex()}---which takes an empty dependency list \texttt{()}---to establish the shared vertex angle $\angle EGD$ via \texttt{ref\_ang(a\_EGD, a\_EGD)}. Next, step \texttt{[04]} invokes \texttt{asa(2, 1, 3)}, referencing the angle, included-side, and shared-angle conclusions from steps \texttt{[02]}, \texttt{[01]}, and \texttt{[03]} in Angle-Side-Angle order to deduce the triangle congruence $\triangle EGH \cong \triangle FGD$ (\texttt{con\_tri(t\_EGH, t\_FGD)}). Finally, step \texttt{[05]} applies \texttt{cpctc(4)} to the triangle congruence from step \texttt{[04]} to conclude $\seg{FG} \cong \seg{HG}$ (\texttt{con\_seg(FG, HG)}), matching the target goal. Together, these step references make the proof's dependency chain explicit, enabling automated step-by-step verification without pre-authored solution trees (\ref{dr:checkable}). \Cref{fig:example-dsl} shows the complete DSL file assembling all of these components---point placements, object declarations, premises, goal, and proof steps---for the example in \cref{fig:example}.

\begin{figure}[H]
\begin{Verbatim}[numbers=left,numbersep=8pt,xleftmargin=3em,breaklines=true,fontsize=\small,commandchars=\\\{\}]
\dslKw{title:} \dslEx{"Overlapping triangle congruence"}
\dslKw{premises:}\DSLlabel{premises}
\dslKw{pt:} \dslPt{E} (2, 8.3, b), \dslPt{F} (4.8, 5.3, bl), \dslPt{G} (7, 3, b), \dslPt{H} (9.2, 5.3, br), \dslPt{D} (12, 8.3, b)\DSLlabel{points}
\dslKw{tri:} \dslObj{t_EGH} \dslObj{t_FGD}\DSLlabel{triangles}
\dslKw{ang:} \dslObj{a_EGD}\DSLlabel{angle}
\dslId{[d_1]} \dslSt{on_line}(\dslObj{EG}, \dslPt{F})\DSLlabel{d1}
\dslId{[d_2]} \dslSt{on_line}(\dslObj{DG}, \dslPt{H})\DSLlabel{d2}
\dslId{[g_1]} \dslSt{con_seg}(\dslObj{EG}, \dslObj{DG})\DSLlabel{g1}
\dslId{[g_2]} \dslSt{con_ang}(\dslObj{a_GEH}, \dslObj{a_GDF})\DSLlabel{g2}
-> \dslSt{con_seg}(\dslObj{FG}, \dslObj{HG})\DSLlabel{goal}

\dslKw{steps:}\DSLlabel{steps}
\dslId{[01]} \dslRsn{given}(\dslId{g_1}) -> \dslSt{con_seg}(\dslObj{EG}, \dslObj{DG})\DSLlabel{step1}
\dslId{[02]} \dslRsn{given}(\dslId{g_2}) -> \dslSt{con_ang}(\dslObj{a_GEH}, \dslObj{a_GDF})\DSLlabel{step2}
\dslId{[03]} \dslRsn{reflex}() -> \dslSt{ref_ang}(\dslObj{a_EGD}, \dslObj{a_EGD})\DSLlabel{step3}
\dslId{[04]} \dslRsn{asa}(\dslId{2}, \dslId{1}, \dslId{3}) -> \dslSt{con_tri}(\dslObj{t_EGH}, \dslObj{t_FGD})\DSLlabel{step4}
\dslId{[05]} \dslRsn{cpctc}(\dslId{4}) -> \dslSt{con_seg}(\dslObj{FG}, \dslObj{HG})\DSLlabel{step5}
\end{Verbatim}
\caption{The proof from \cref{fig:example}, translated into our DSL.}
\label{fig:example-dsl}
\end{figure}

\paragraph{Partial proof states.}
Beyond complete proofs, the DSL allows a step to omit any combination of its reason, dependencies, or conclusion---requiring only its step identifier---and permits syntactically valid but logically invalid deductions. This allows \Ghost to capture a student's proof before it is finished (\ref{dr:partial}) as well as intermediate errors, relying on the proof checker (\cref{sec:proof-checker}) to determine which steps remain valid and return diagnostic feedback where reasoning breaks down (\ref{dr:feedback}).

\subsection{Proof Checker}
\label{sec:proof-checker}

\begin{figure}[t!]
\centering
\includegraphics[width=\linewidth]{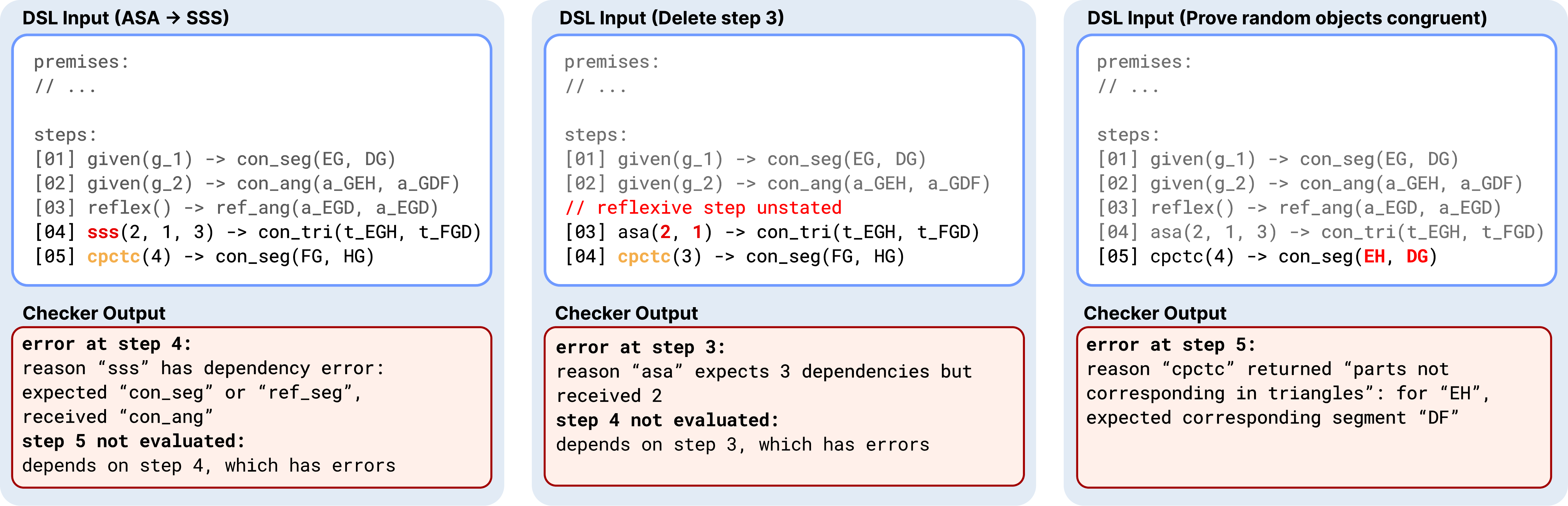}
\caption{Examples of how the \Ghost checker returns errors that call out issues with the \textit{logical, geometric argument} across three different cases. Upstream dependency errors will mark any steps that subsequently rely on steps that are logically or syntactically invalid (shown in the left and center cases).}  
\label{fig:errors}
\end{figure}

\Ghost's checker is designed to validate proofs at the same level of abstraction used in secondary-level geometry. Rather than reducing each proof step to low-level geometric axioms, the checker directly supports the definitions, postulates, and theorems used in secondary school proofs. Therefore, students can write proofs in the same form they are taught without translating their reasoning into lower-level axiomatic steps. For the example in~\cref{fig:example}, our checker verifies whether the conditions for ASA are satisfied using the established angle and side congruences and the diagram premises. To accommodate the conventions described in~\cref{sec:example}, we designed our checker not to require students to formally prove implicit diagrammatic properties. Instead, students only need to identify these relationships from the diagram and specify them as diagram premises. The checker also separates symbolic validity from diagram coordinates. Because coordinates are used only to render the diagram, changing the visual layout cannot change whether a proof is accepted.

% \Ghost's checker is designed to validate proofs at the same level of abstraction used in secondary school geometry. Rather than reducing each proof step to low-level geometric axioms, the checker directly supports the definitions, postulates, and theorems used in secondary school proofs. Therefore, students can write proofs in the same form they are taught without translating their reasoning into lower-level axiomatic steps. For example, in \cref{fig:example}, the student can justify $\triangle EGH \cong \triangle FGD$ directly using ASA. They only need to identify the relevant geometric relationships from the diagram and specify them as premises, rather than formally proving them from low-level axioms. For instance, students do not need to prove the uniqueness of the intersection of rays $\overrightarrow{EH}$ and $\overrightarrow{GD}$ at point $H$, and of $\overrightarrow{DF}$ and $\overrightarrow{GE}$ at point $F$. They only need to visually identify these intersections in the diagram and specify them as diagram premises. Our checker uses the diagram premises to identify the corresponding angles and verifies whether the conditions for ASA (e.g., $\overline{EG} \cong \overline{DG}$, $\angle GEH \cong \angle GDF$, and $\angle EGD \cong \angle EGD$) are satisfied. The checker also separates symbolic validity from diagram coordinates. Because coordinates are used only to render the diagram, changing the visual layout cannot change whether a proof is accepted.

Beyond supporting secondary school geometric reasoning, the checker must also ensure that each step is logically justified before its conclusion can be used in subsequent steps. To achieve this, the checker evaluates a proof incrementally. At step $i$, the proof state contains the problem premises and the conclusions of all previously validated steps. A new step $(\varphi_i,\rho_i,D_i)$ is evaluated against only these available facts. For example, when proving $\triangle EGH \cong \triangle FGD$ in our example proof, a student may incorrectly justify the step with SSS instead of ASA (shown in \cref{fig:errors}: Left). In this case, the checker returns an error because there is not enough known information to use \verb|sss| at step 4. As a result, the triangle congruence is not available to the later CPCTC step. By excluding invalid steps from the proof state, the checker prevents errors from propagating and localizes the first step where the argument becomes invalid.

We separate step validation into structural and logical checks. This separation is important for useful feedback: a malformed proof step and an incorrect geometric argument require different corrections from the student. The checker validates each step through the following procedure: it first verifies that every referenced object exists, then checks that statement and reason arguments have the expected types. Next, it ensures that dependencies refer only to available premises or earlier validated steps. Lastly, it determines whether the selected reason $\rho_i$ justifies the conclusion $\varphi_i$ from those dependencies and the geometric relationships established in the current proof state. As a result, the checker can distinguish between different types of errors, such as missing dependencies (shown in \cref{fig:errors}: Center), and improper statements (\cref{fig:errors}: Right).

Each supported reason specifies the conditions required for its application. If a step satisfies these conditions, the checker adds its conclusion to the proof state for use by later steps. A proof is accepted only if every step is valid and the conclusion of some step matches the stated goal. The same checking process applies to partial and incorrect proofs. When validation fails, the checker reports the failed step and the corresponding checking condition. Thus, feedback does not require a completed proof: the checker can diagnose an error at the point where it occurs and continue to represent the student's current proof state. This design fulfills \ref{dr:feedback}.

The checker is implemented in Rocq. We extract OCaml from \Ghost's Rocq implementation, then use wasm\_of\_ocaml~\cite{wasm_of_ocaml} to compile the OCaml to WebAssembly~\cite{webassembly}, which runs in the browser. \Cref{sec:formalization} evaluates the soundness and non-vacuity of this formalized checker.

\subsection{Proof Renderer}\label{sec:sys-render}

\begin{figure}[t!]
\centering
\includegraphics[width=\linewidth]{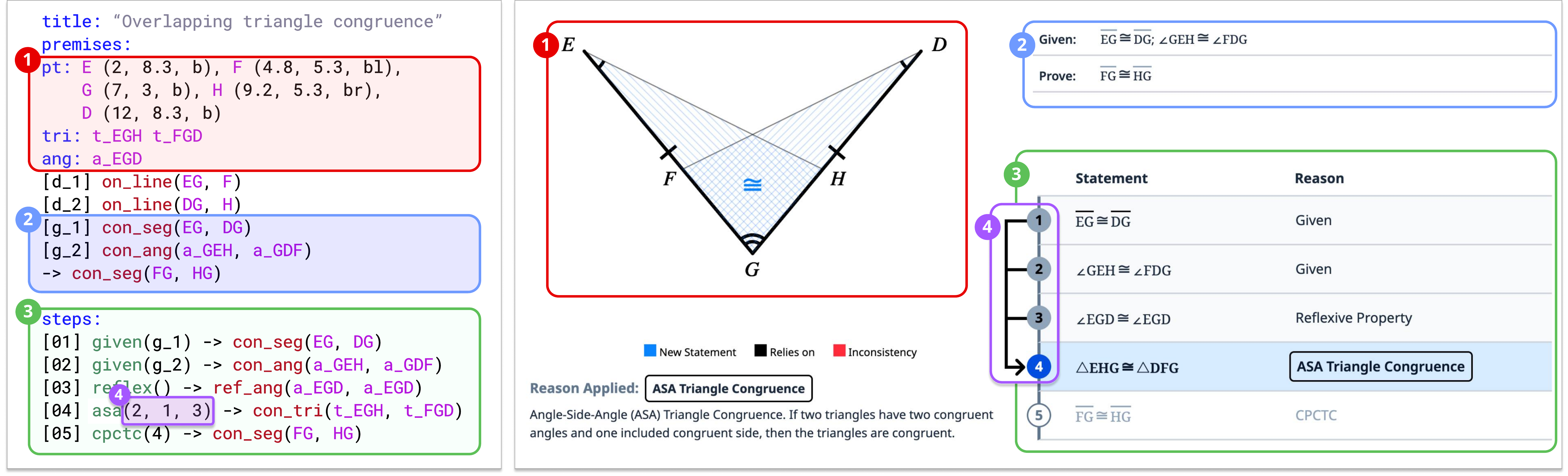}
\caption{Comparison between the \Ghost proof structure and the generated \Ender interactive proof for the proof introduced in \cref{sec:example}. \textbf{Left}: the example proof represented in \Ghost. \textbf{Right}: \Ender interface illustrating the state of the proof at step 4. Similar renderings are generated for each included step in the \Ghost proof, and a user can freely navigate between them by clicking on a row. \protect\redlabel{1} The diagram's appearance is determined by the declared geometric objects. \protect\bluelabel{2} The premises and \protect\greenlabel{3} proof steps are converted to mathematical notation. \protect\uilabel{4} Any dependencies on previous steps are explicitly connected to the current step.} 
\label{fig:ender}
\end{figure}

The proof rendering component uses \Ender~\cite{harriman2026endervlhcc}. \Ender includes various \textit{scaffolding} components which help students to comprehend the proof. We selected \Ender for three reasons: (1) its design is based on learning science theory, (2) its design has been validated through a user study with secondary school students, and (3) it includes several additional components that require knowledge of the current state of the proof, such as adding tick marks to match the current state, special highlighting for errors, and explicitly drawing arrows to dependent steps. Reason (3) is especially important because a self-contained, semantically rich DSL allows the same proof state to be represented in multiple ways---including highly scaffolded renderings---without needing supplementary data. \cref{fig:ender} shows how each component of the \Ender design maps to our DSL and proof checker. Interaction with the \Ender interface is done by clicking on a step (including the givens and the prove statement). This changes the rendering to show the state of the proof at that step, including previously established information, what is currently being concluded, the definition of the current reason, and color-coding to draw attention to errors. We now walk through the DSL file top-to-bottom and describe how each component influences the rendering, beginning with the premises block.

\subsubsection{Rendering Premises}
Each point in the \Ghost DSL is accompanied by an ($x$, $y$, offset) triplet. The ($x$, $y$) coordinates are used to position the point on an SVG canvas. The third argument takes one of eight possible values and determines the label's relative offset from the point's center (top, bottom, bottom-left, bottom-right, right, and so on). Any objects that are declared in the premises will be rendered. In this case, triangles $\triangle EGH$ and $\triangle FGD$. Angles do not render by default, so $\angle EGD$ is not displayed until a congruence tick mark is added to it at step 3 in the proof. Diagram premises are unnecessary for the renderer because every point has a hard-coded coordinate value, although it may be beneficial to consider them if constraint-based layout engines are adopted in the future. Each given premise is rendered using mathematical notation on one line. These are followed by the goal of the proof.

\subsubsection{Rendering Steps}
Each row with a step identifier in the DSL corresponds to one line in the renderer, including empty or incomplete steps. Each statement is converted to mathematical notation and each reason is converted to its full text representation. Dependencies on previous steps are displayed on the proof with arrows pointing between the current step and the previous ones. For many types of statements, tick marks are added to the diagram to keep track of known information. \Ghost automatically keeps track of how many of each type of mark are present in the diagram so that no repeats are present.

To display correctness, steps with errors are highlighted in red, while correct steps are highlighted in blue. Depending on the type of error, additional annotations are presented, consistent with \Ender's original design. The output of the proof checker is used to determine how a particular step should be rendered as correct or incorrect.

Compared to the original implementation of \Ender, we extended the set of supported statements and reasons to match \Ghost (9 up to 43 statements and 18 up to 89 reasons). Additionally, adapting \Ender to our use case meant that \Ender could be refactored into a clean split between geometric logic and rendering. The original version required the programmer to declare both within the same file. Excluding shared components and definitions of helper functions, the 12 proofs originally implemented in \Ender took about an average of 162 lines of code per proof (1950 total). Reproducing the same proofs with \Ghost takes 9 times fewer lines of code overall, with an average of 18 lines per proof (220 total).

\subsection{Program mutation}
One benefit of using a structured DSL is that it allows \Ghost proofs to be altered using program mutation techniques. Since statements, reasons, dependencies, and steps are represented explicitly, these components can be modified independently without reconstructing the entire proof. The result remains a valid DSL program and can therefore be processed by the same renderer and checker. To illustrate this capability, we briefly introduce candidate mutation operators applicable to \Ghost proofs. These operators can systematically generate extensive sets of partial or incorrect proofs to support future applications, such as automated problem authoring and dataset creation.

We choose mutations that act on different components of the proof representation, allowing a small set of operators to capture a broad range of partial and incorrect proof states. Treating these components as separate also keeps each mutation localized to a specific part of the DSL. To describe these transformations, we write $P \longmapsto_{\mu} P'$ when mutation $\mu$ transforms proof $P$ into $P'$. A generated proof may contain multiple mutations: $P_0 \longmapsto_{\mu_1}
P_1 \longmapsto_{\mu_2} \cdots \longmapsto_{\mu_k}
P_k,$ where $P_0$ is a validated proof and $P_k$ is the resulting incorrect or partial proof. Each $\mu_i$ records its mutation type, affected step, and modification. For a proof step $s_i=(\varphi_i,\rho_i,D_i)$, we define mutation operators according to the component they modify:
\begin{itemize}
    \item \textbf{Conclusion mutation} $(\varphi_i,\rho_i,D_i) \longmapsto (\varphi_i',\rho_i,D_i).$ This operator modifies the concluding statement $\varphi_i$ and leaves the reason and dependencies unchanged. We use three variants. \textit{Random object replacement} changes one geometric object to another object of the same type, without considering the geometric relationship between them. \textit{Structured replacement} instead chooses a replacement that is geometrically related to the original object or predicate. \textit{Repeated-conclusion replacement} replaces the current conclusion with one that has already appeared earlier in the proof.

    \item \textbf{Reason mutation} $(\varphi_i,\rho_i,D_i) \longmapsto (\varphi_i,\rho_i',D_i).$ This operator modifies the reason $\rho_i$ and preserves the conclusion and dependencies. The replacement reason is selected from reasons related to the original reason.

    \item \textbf{Step mutation} 
    $P \longmapsto P \setminus \{s_i\}.$ This operator deletes a proof step and updates the remaining references and step numbers. It can either remove a randomly selected non-final step or target a step that depends on a diagram premise.
\end{itemize}

Together, these mutation operators demonstrate both the practical utility of \Ghost's structured representation and how well the architecture satisfies its design requirements. Practically, mutating a single validated proof $P_0$ enables teachers and researchers to automatically synthesize diverse fill-in-the-blank exercises, realistic student misconceptions, and labeled error datasets without manually scripting fault trees. Architecturally, the fact that every mutated program $P_k$ remains a first-class artifact processed end-to-end underscores the synergy between the DSL, checker, and \Ender renderer: the system natively represents incomplete and erroneous states (\ref{dr:partial}), verifies them automatically without pre-authored solution keys (\ref{dr:checkable}), traces how an injected fault propagates to downstream steps (\ref{dr:feedback}), and renders even broken or partial proofs into interactive \Ender walkthroughs (\ref{dr:visual}).
    
    % \item \textbf{Statement/object replacement} $(\varphi_i,\rho_i,D_i)
    % \longmapsto
    % (\varphi_i',\rho_i,D_i).$ This mutation changes a predicate or geometric object in $\varphi_i$ and preserves the remaining step structure. This mutation has two variants: \textit{random replacement} selects any available object of the same type; \textit{structured replacement} selects a related predicate or geometric object based on relationships encoded by the DSL.

    % \item \textbf{Reason/conclusion replacement} $(\varphi_i,\rho_i,D_i)
    % \longmapsto
    % (\varphi_i,\rho_i',D_i) \text{ or }
    % (\varphi_i,\rho_i,D_i)
    % \longmapsto
    % (\varphi_j,\rho_i,D_i).$ This mutation has two variants: \textit{related-reason replacement} changes the reason and preserves the conclusion; \textit{repeated-conclusion replacement} changes the conclusion and preserves the reason.

    % \item \textbf{Step removal} $P
    % \longmapsto
    % P \setminus \{s_i\}.$ This mutation deletes a proof step and updates the remaining references and step numbers. It can either remove a randomly selected non-final step or target a step that depends on a diagram premise.

\section{Evaluation}\label{sec:eval}
We will now discuss our evaluation of \Ghost. First, we present descriptions of our formalization of the \Ghost checker. Given that the Rocq formalization is a re-implementation of an earlier TypeScript checker, we include a discussion of interesting cases that only surfaced due to our comparison of the two implementations. Lastly, we evaluate \Ghost's expressiveness (\ref{dr:expressiveness}) and conceptual alignment (\ref{dr:alignment}) by creating a proof extraction pipeline and using it to express proofs from a standard secondary school geometry textbook. 

\subsection{Formalization}
\label{sec:formalization}

In evaluating our proof checker, we asked the following questions:

\begin{enumerate}[label=\textbf{F\arabic*}, ref=F\arabic*]
\item\label{formal:sound} Does the proof checker reject all proofs of false statements (i.e. is it \emph{sound})?
\item\label{formal:nonvacuous-geometry} Is there a model of the geometric axiomatic system in which the checker interprets statements (i.e. do we use \emph{non-vacuous geometry})?
\item\label{formal:nonvacuous-checker} Does the checker accept any proofs (i.e. do we have a \emph{non-vacuous checker})?
\item\label{formal:nonvacuous-proofs} Do any accepted proofs have sets of coordinates satisfying their premises (i.e. do we have \emph{non-vacuous proofs})?
\end{enumerate}

To answer these questions, we used large language models to port our checker from TypeScript to 16k lines of Rocq~\cite{rocq-9.1}, of which about 800 lines make up the human-audited interface described in this section.\footnote{All Rocq specification, implementation, and proof files are available in our supplemental materials.} All theorems in this section are proven in Rocq 9.1 using no Rocq axioms. We built on top of GeoCoq~\cite{geocoq}, which provides the following definition:

\begin{definition}
A \emph{Euclidean Tarski plane} is a set of points with a ternary \emph{betweenness} relation and a quaternary \emph{congruence} relation, which we write as $\bet{A}{B}{C}$ and $\seg{AB} \cong \seg{CD}$ respectively, that satisfies the following geometric axioms. (Note: three points $A, B, C$ are said to be \emph{collinear} if $\bet{A}{B}{C}$ or $\bet{B}{C}{A}$ or $\bet{C}{A}{B}$.)
\begin{enumerate}[label=\textbf{A\arabic*}, ref=A\arabic*]
\item\label{ax:pseudo-reflexivity} \emph{pseudo-reflexivity:} $\seg{AB} \cong \seg{BA}$.
\item\label{ax:inner-transitivity} \emph{inner transitivity:} if $\seg{AB} \cong \seg{CD}$ and $\seg{AB} \cong \seg{EF}$ then $\seg{CD} \cong \seg{EF}$.
\item\label{ax:congruence-identity} \emph{identity of congruence:} if $\seg{AB} \cong \seg{CC}$ then $A = B$.
\item\label{ax:segment-construction} \emph{segment construction:} there always exists an $E$ such that $\bet{A}{B}{E}$ and $\seg{BE} \cong \seg{CD}$.
\item\label{ax:five-segment} \emph{five segment:} if $\seg{AB} \cong \seg{A'B'}$, $\seg{BC} \cong \seg{B'C'}$, $\seg{AD} \cong \seg{A'D'}$, $\seg{BD} \cong \seg{B'D'}$, $\bet{A}{B}{C}$, $\bet{A'}{B'}{C'}$, and $A \neq B$, then $\seg{CD} \cong \seg{C'D'}$.
\item\label{ax:betweenness-identity} \emph{identity of betweenness:} if $\bet{A}{B}{A}$ then $A = B$.
\item\label{ax:inner-pasch} \emph{inner Pasch:} if $\bet{A}{P}{C}$ and $\bet{B}{Q}{C}$ then there exists an $X$ such that $\bet{P}{X}{B}$ and $\bet{Q}{X}{A}$.
\item\label{ax:lower-dimension} \emph{lower dimension:} three noncollinear points exist.
\item\label{ax:decidable-equality} \emph{decidable equality:} either $A = B$ or $A \neq B$.
\item\label{ax:upper-dimension} \emph{upper dimension:} if $P \neq Q$, $\seg{AP} \cong \seg{AQ}$, $\seg{BP} \cong \seg{BQ}$, and $\seg{CP} \cong \seg{CQ}$, then $A, B, C$ are collinear.
\item\label{ax:euclid} \emph{Euclid:} if $\bet{A}{D}{T}$, $\bet{B}{D}{C}$, and $A \neq D$, then there exist $X, Y$ such that $\bet{A}{B}{X}$, $\bet{A}{C}{Y}$, and $\bet{X}{T}{Y}$.
\end{enumerate}
\end{definition}

The last three axioms are optional extensions to GeoCoq's eight core Tarski axioms. We need \ref{ax:decidable-equality} because many places in our soundness proof case-split on whether two named points coincide. We need \ref{ax:upper-dimension} for reasons about inscribed angles, which work for circles but not spheres. We need \ref{ax:euclid} for the triangle angle sum and every reason built on it, which require the parallel postulate.

\begin{theorem}[\ref{formal:nonvacuous-geometry}]\label{thm:plane}
$(\overline{\mathbb{Q}} \cap \mathbb{R})^2$ is a Euclidean Tarski plane if we define $\seg{AB} = \{zA + (1 - z)B : 0 \leq z \leq 1\}$ with $B \in \seg{AC}$ taken literally and $\seg{AB} \cong \seg{CD}$ meaning $\|B - A\| = \|D - C\|$.
\end{theorem}

\cref{fig:example-dsl} shows the translation of \cref{fig:example} into \Ghost's DSL. Note that the coordinates given in the \texttt{pt} line do not satisfy the betweenness premises \texttt{d\_1} and \texttt{d\_2}, which does not matter to \Ghost as we mentioned in \ref{dr:visual}. We formalize this constraint in a pre-parse step:

\begin{definition}
The \emph{problem part} of a \Ghost proof file is the substring from after the \texttt{pt} line to before the \texttt{steps} line.
\end{definition}

Then our soundness theorem statement only needs to consider the syntax and semantics of the problem part:

\begin{definition}
A \emph{problem} consists of a list $\Delta$ of object declarations (segments, angles, triangles, quadrilaterals, circles, arcs), a list $\Gamma$ of premise statements, and a goal statement $\varphi$, each naming its points by single letters.
\end{definition}

The syntax of the problem part is a subset of the syntax in \cref{fig:dsl-grammar}:

\begin{definition}
A string \emph{parses as} the problem $(\Delta, \Gamma, \varphi)$ if, after deleting whitespace and \texttt{//} comments, each line is one of the following (with exactly one line being the goal, and all statements using forms from Appendix~\ref{sec:semantics}): (1) blank; (2) a declaration $\delta \in \Delta$: a tag \texttt{seg:}, \texttt{ang:}, \texttt{tri:}, \texttt{quad:}, \texttt{circ:}, or \texttt{arc:} followed by names of that kind; (3) a premise $\gamma \in \Gamma$: \texttt{[g\_}$n$\texttt{]} or \texttt{[d\_}$n$\texttt{]} followed by a statement; or (4) the goal $\varphi$: \texttt{->} followed by a statement.
\end{definition}

\begin{theorem}[\ref{formal:sound}]
If the \Ghost checker accepts a proof, then its problem part parses as $(\Delta, \Gamma, \varphi)$ such that for every $\sigma$ mapping point names to points in some Euclidean Tarski plane, the conclusion $\llbracket \varphi \rrbracket_\sigma$ is implied by the premises $\bigwedge_{\gamma \in \Gamma} \llbracket \gamma \rrbracket_\sigma$ under the well-formedness conditions of the declarations $\bigwedge_{\delta \in \Delta} \llbracket \delta \rrbracket_\sigma$ as defined in Appendix~\ref{sec:semantics}.
\end{theorem}

We consider our earlier goal of avoiding Rocq axioms to be essential to maintaining trust in our system's correctness while keeping a small human-facing audit surface. In order to meet this goal, we had to rewrite proofs of several GeoCoq lemmas ourselves, because many of them depend transitively on the axiom \texttt{Eq\_rect\_eq} (uniqueness of identity proofs). For instance, every lemma in GeoCoq's development of inscribed angles uses it, so we re-proved the two lemmas responsible and copied the rest.

\begin{theorem}[\ref{formal:nonvacuous-checker}]
The \Ghost checker accepts the proof in \cref{fig:example-dsl}, along with hundreds of others from \cref{sec:extract}.
\end{theorem}

\begin{theorem}[\ref{formal:nonvacuous-proofs}]
Rounding each \texttt{pt} coordinate to the nearest integer in \cref{fig:example-dsl} satisfies the problem's premises and declaration well-formedness conditions in the plane from \cref{thm:plane}.
\end{theorem}

Note that \ref{formal:nonvacuous-proofs} does not imply that \emph{every} proof accepted by \Ghost is non-vacuous. Because pedagogy sometimes benefits from the \texttt{pt} coordinates not satisfying the problem's premises as discussed in \ref{dr:visual}, proving a problem non-vacuous can require synthesizing a numerical solution, which is outside of our scope.

\subsection{Findings from Porting the Proof Checker}
This section discusses interesting cases highlighted during the process of translating an initial version of our checker from TypeScript into the Rocq implementation we currently use. The original checker was developed in TypeScript because it was a language familiar to us and allowed the checker to run in the browser. It allowed us to build a checker that \textit{felt} right, but it had some bugs. The cases we highlight here fall into two categories: bugs caused by the original checker being \textit{too flexible}, which would have been difficult to find manually or with unit testing, and instances where the Rocq checker was \textit{too strict} and was loosened to match a desirable property of the TS checker.

In proving our soundness theorem, we caught several real bugs in the original TypeScript implementation of the \Ghost proof checker. For example, it stored the vertex correspondence of each triangle congruence as mutable state on the triangle itself, so a later step could change what an earlier one meant: it accepted a proof deriving $\triangle DEF \cong \triangle GHI$ by transitivity from two SSS steps and then using CPCTC to conclude $\seg{EF} \cong \seg{IG}$, which does not follow. It also accepted SSS steps citing the same side twice, transitivity of parallelism between unrelated lines, and an inscribed-angle rule proving a $45^\circ$ angle congruent to a $135^\circ$ one. The Rocq checker rejects all of these.

In contrast, there were several instances where the Rocq checker was too strict and eliminated some desirable qualities of the TypeScript implementation. For example, the original TypeScript checker allowed triangles to be referenced by any permutation of its points. So, in the example proof, the statement $\triangle EGH \cong \triangle FGD$ would evaluate to true. However, ASA establishes the correspondence $E \leftrightarrow D$, $G \leftrightarrow G$, $H \leftrightarrow F$, so read strictly, the statement would be false. Following textbook practice, we adjusted the Rocq definition of \texttt{con\_tri} to mean congruence under \emph{some} correspondence, and \texttt{cpctc} recovers the correspondence from the step that proved it rather than from the written order. The Rocq checker also silently disallowed special types of parallelograms (rhombi, rectangles) from being used in reasons that should work with all parallelograms. This made it necessary to explicitly declare that a rhombus is a type of parallelogram before proceeding.

% These cases highlighted misalignment between the two checkers, and  transversal def being too strict, triangle ordering, linear pair needs on\_line and a redundant supplementary

\subsection{Extraction of Textbook Proofs}\label{sec:extract}
We evaluate \ref{dr:expressiveness} and \ref{dr:alignment} by asking the following questions:
\begin{enumerate}[label=\textbf{P\arabic*}, ref=P\arabic*]
    \item \label{P1} \textbf{Secondary School Proof Expressiveness (\ref{dr:expressiveness}):} Can the system accurately parse and represent standard secondary school geometric primitives, naming conventions, overlapping visual objects (e.g., vertical or supplementary angles), and common proof statements/reasons directly from student text or formal inputs?
    \item \label{P2} \textbf{Diagrammatic \& Non-Degenerate Inference (\ref{dr:alignment}):} Does the extraction pipeline correctly infer implicit topological properties (such as betweenness, line intersections, and shared angles) directly from the diagram?
\end{enumerate} 
\begin{figure}
        \centering
        \includegraphics[width=\linewidth]{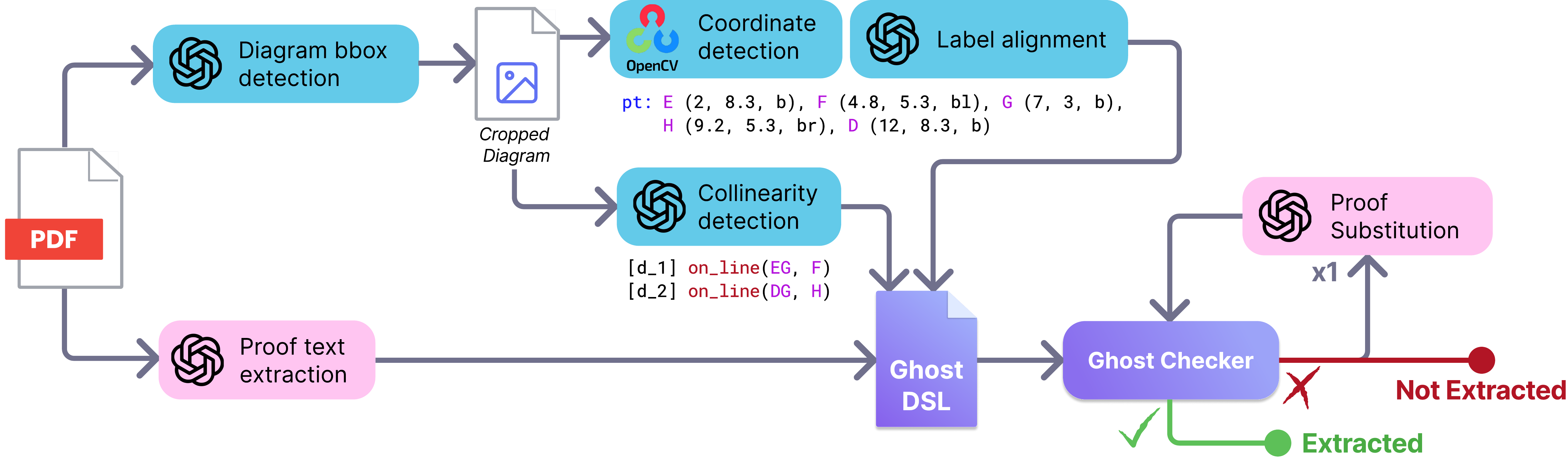}
        \caption{Overview of the extraction pipeline from PDF to \Ghost proof. The turquoise section shows diagram extraction, and the pink shows proof text extraction. If the initial extraction fails, extraction is retried once. All LLM components ran with GPT-5.5 Medium~\cite{openai2026gpt55}. Prompts for each agent in the pipeline are provided in Appendix~\ref{sec:prompts}.}
        \label{fig:extraction-pipeline}
    \end{figure}
    
To answer these questions, we built and applied a proof-extraction pipeline that converts textbook problems into \Ghost proof files. \Cref{fig:extraction-pipeline} summarizes the pipeline from textbook chapter input to the final \Ghost representation. This provides a concrete test of whether \Ghost can represent the proof at the intended level of abstraction and generate the information required for checking and rendering.

The pipeline processes each page through two parallel components: diagram extraction and proof-text extraction. The diagram-extraction component first locates the diagram associated with the proof. It then extracts the labeled points and geometric structure needed to render the diagram. In parallel, the proof-text extraction component converts the problem statement and provided solution into \Ghost's DSL. The outputs of the two components are then combined into a single \Ghost proof file and passed to the checker.

\subsubsection{Diagram extraction}
Because each textbook page may contain multiple visual and textual elements, the pipeline must first isolate the diagram associated with the proof. We prompt GPT-5.5 Medium~\cite{openai2026gpt55} to predict the diagram's bounding box in normalized coordinates. The prompt for this task is included in Appendix~\ref{sec:crop-diagram-prompt}. The diagram is localized in two passes. The first pass identifies a generous bounding box around the diagram to avoid excluding geometric elements or labels. The second pass refines this box by removing surrounding proof text and whitespace. A pre-processing script converts the returned coordinates to pixel coordinates and crops the diagram from the original page. The resulting image is then passed to the coordinate-extraction component described in \cref{sec:coordinate-extraction}, which produces the labeled coordinates and geometric relations used by \Ghost's renderer.

\subsubsection{Coordinate extraction}
\label{sec:coordinate-extraction}

The coordinate-extraction module uses a hybrid architecture that combines deterministic computer vision algorithms for spatial object detection with a multimodal LLM alignment stage for label matching and positioning. The computer vision stage isolates geometric primitives directly from the image. The input diagram undergoes initial image normalization processing, including grayscale conversion, Gaussian smoothing, and adaptive thresholding to produce a binarized representation. We then use Hough transform-based methods to detect line segments, point markers, and circles. To prevent curved arcs from triggering false-positive line detections, detected circle boundaries are explicitly suppressed prior to running line-extraction algorithms. Following detection, adjacent or fragmented line segments are merged through a consolidation step, from which explicit point intersections, segment relationships, and spatial tangencies are derived. Finally, redundant feature points are de-duplicated within a spatial distance threshold, and all extracted geometric coordinates are normalized relative to the diagram's bounding box. The LLM stage infers the mapping from coordinates to symbolic labels and relative text positions based on three inputs: the original diagram, normalized coordinates, and a constrained prompt specifying output format. The prompt is included in Appendix~\ref{sec:coordinate-alignment-prompt}.

\subsubsection{Text extraction}

The proof text extraction component maps the textbook problem and its solution to the statements and reasons supported by \Ghost. This is not always a direct transcription. Secondary school textbook proofs can leave dependencies implicit, use terminology that differs from \Ghost's DSL (i.e., reasons are commonly abbreviated, such as ``transv.'' for transversal), or include intermediate reasoning that \Ghost does not represent directly. We provide the LLM with the original problem and solution, along with the \Ghost DSL specification, including the supported statements, reasons, and proof syntax. We then prompt the model to identify the geometric objects, givens, and goal; translate each proof step into a \Ghost statement and reason; and recover dependencies between proof steps when the textbook solution makes them implicit. The model produces a candidate \Ghost proof that can be passed directly to the checker. The full prompt is provided in~\cref{sec:proof-text-prompts}. The resulting proof may normalize notation or make implicit dependencies explicit, but follows the same underlying argument as the textbook solution. The only exceptions were three textbook proofs that used algebraic substitutions where the transitive property of congruence could be directly swapped in to make the proof compatible with \Ghost. For these cases, we prompt the model to replace the unsupported algebraic steps with their corresponding congruence statements while preserving the original proof goal (full prompt in Appendix~\ref{sec:substitution-prompt}). 

We pass each generated proof to the \Ghost checker. We count a proof as successfully extracted only when the checker accepts the complete proof and it derives the original goal. Checker validation therefore serves as a semantic constraint on the LLM output rather than relying only on syntactic conformance to the DSL.

% The text extraction converts textbook proof problems and their provided solutions into \Ender's syntax. Since the textbook proofs vary in structure and level of detail, the pipeline uses an LLM to flexibly interpret different proof formats.

% \paragraph{Pipeline} PDF page/image $\rightarrow$ checker-guided prompt $\rightarrow$ LLM proof conversion $\rightarrow$ Ender proof text and point labels

\subsubsection{Results}

To assess whether \Ghost supports the range of geometric reasoning taught in secondary school, we evaluate its ability to represent and verify proofs from a standard secondary school geometry textbook, \textit{Holt Geometry}~\cite{holtgeometry}. This requires representing the statements and reasons in written proofs, along with geometric relationships implicitly conveyed through diagrams. We applied the proof-extraction pipeline to all 102 in-scope deductive proofs in the textbook. 

We assess extraction correctness using two criteria. First, the \Ghost checker must accept every deduction and confirm that the proof establishes its stated goal. Second, the encoded premises, diagrammatic relationships, and goal must accurately reflect the original textbook problem. Both criteria are necessary because an LLM may misinterpret the original problem and extract a logically valid proof that does not faithfully represent the textbook source. Only proofs satisfying both conditions contribute to the reported coverage. 

Of the 102 proofs, 99 were successfully extracted and verified, achieving 97.06\% coverage. This result demonstrates that \Ghost can represent the large majority of in-scope textbook proofs using its existing geometric vocabulary and secondary school-level reasoning rules.

\begin{figure}[H]
    \centering
    \includegraphics[width=0.9\linewidth]{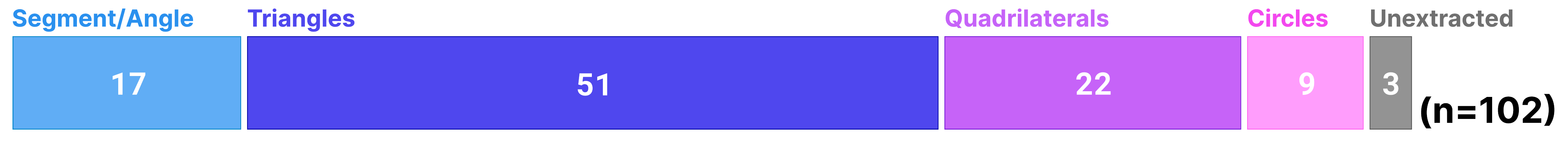}
    \caption{We successfully extracted 99 of the 102 symbolic proofs from \textit{Holt Geometry}~\cite{holtgeometry}. The extracted proofs span the core secondary school geometry topics.}
    \label{fig:proof_topics}
\end{figure}

\paragraph{Proof Expressiveness (\ref{P1})} 
The 99 successfully extracted proofs cover a broad range of secondary school geometry topics, including line and angle relationships, triangle congruence and similarity, and other geometric properties (\cref{fig:proof_topics}). Circle proofs are less represented because the textbook only has one chapter on circles. The three unsuccessful proofs all involve some computational reasoning beyond \Ghost's scope, which falls outside the system's intended focus on symbolic geometric proofs. These results show that \Ghost can represent most in-scope secondary school geometric proofs using its existing vocabulary of geometric statements and reasoning rules.

\paragraph{Diagrammatic inference (\ref{P2})}
We evaluated the diagram-extraction pipeline on 88 distinct diagram instances from the textbook. The number of diagrams is smaller than the 102 proofs because multiple proof problems may share the same diagram. The system achieved fully automatic, end-to-end correct extraction without human intervention in 75\% of cases ($n=66$). The remaining failure modes were caused primarily by visual ambiguities in complex overlapping line arrangements or misalignments during the LLM label-binding step. Of the 22 failure cases, 19 involved label mismatches; that is, the extraction pipeline correctly detected the points but failed to match their labels with those used in the proof. For these cases, we successfully resolved the mismatches by prompting GPT-5.5 to realign the detected points with the proof. The remaining 3 involved coordinate-scaling errors, which we manually corrected. With these refinements, all 88 diagrams were successfully converted into \Ghost-compatible representations consisting of labeled coordinates and geometric relations, demonstrating the pipeline's effectiveness with limited manual intervention.

% This one is moved from the Coordinate extraction section: We evaluated the coordinate extraction pipeline across a benchmark of 85 textbook diagram instances from \emph{Holt's High School Geometry}. The system achieved fully automatic, end-to-end correct extraction without human intervention in 75.29\% of cases (n=64). The remaining failure modes stemmed primarily from visual ambiguities in complex overlapping line arrangements or misalignments during the LLM label-binding step.

\section{Conclusion}\label{sec:conclusion}
In this paper, we introduce \Ghost, a system that combines a DSL for secondary school geometric proof with a specialized proof checker. The DSL-based approach allowed us to share the same representation of geometric proof across multiple components, including the checker and renderer, program mutation, and LLM agents. We evaluated \Ghost's expressiveness and conceptual alignment by extracting real proofs from a popular secondary school geometry textbook, achieving 97.06\% coverage on all its symbolic proofs. Our contribution provides the technical underpinnings necessary to solve the scaling bottleneck in proof problem creation. 

\Ghost opens several directions for future research, including opportunities to scale proof content, design new learning experiences, and improve visual communication for proofs. While \Ghost removes the need to derive a full solution tree for each proof problem, additional developments are still needed to convert the checker's error messages into actionable feedback for a student who only sees the final rendering. Rather than deriving every possible feedback message a student could receive in a given proof, advancements in LLMs have led to increased research on LLM-generated feedback ~\cite{yildiz2025systematic,lipnevich2026mapping,asher2026conditions,asher2026benefit}. Following the neurosymbolic approach used by LLMs such as AlphaGeometry~\cite{trinh2024solving}, the \Ghost checker could be used alongside an LLM to ensure the feedback it generates is valid. Furthermore, \Ghost can be used to expand the set of geometric proofs available. \citet{harriman2026teaching} found that most geometry teachers find it difficult and time-consuming to author their own proof problems. Instead, they tend to recycle course content or adapt materials that they find online. \Ghost can be used alongside program mutation techniques to synthesize new proof problems. This approach is similar to Edgeworth~\cite{ni2024edgeworth}, which used program mutation to generate alternate configurations of conceptual diagrams. However, since all \Ghost proofs are checkable, this helps automatically discard degenerate or vacuous mutants, whereas Edgeworth relied on manual examination. The proof extraction pipeline (\cref{sec:extract}) can also be folded into an end-user interface to help teachers convert their own proof collection to the \Ghost DSL format and tweak problems without any coding experience. Lastly, the current set of proofs expressible by \Ghost could be expanded by incorporating support for numeric values. This would enable \Ghost to represent proofs that include, for example, specific angle measurements, ratios, or algebraic manipulation. 

From a pedagogical perspective, there is potential to iterate on new types of proof problems. For instance, based on our textbook extraction, it is uncommon to see problems that ask students to identify and correct mistakes in other proofs. In other fields of education research, asking a student to compare and contrast multiple \textit{similar} instances of a problem is known to help them gain a deeper understanding~\cite{disessa2004metarepresentation}. Using \Ghost makes it possible to cheaply generate content to test these use cases, along with many others. 

From a visualization perspective, \Ghost's representation of proof state can be used alongside alternate proof visualization methods. For instance, \Ender displays proofs in a two-column format, but students are often exposed to flowchart~\cite{miyazaki2014functions} and paragraph proofs, and there's evidence that working with multiple formats improves proof understanding~\cite{anwar2021effect}. The same \Ghost proof could be rendered in multiple ways, and students could instantly toggle between the representations. Additionally, there are opportunities to explore other visualization methods using recent math augmentation tools like \textsc{Delta}~\cite{dai2026delta}, which provides a library of React components to make typeset formulas interactive. The proof premises from the \Ghost DSL (specifically the geometric objects, diagram premises, and given premises) could also be converted into coordinates and constraints for existing dynamic geometry software such as GeoGebra~\cite{geogebra}. This would convert static diagrams into draggable, interactive figures to help students explore the specific properties of the diagram they're proving.

We believe our approach has applicability beyond the special case of geometric proof. \Ghost provides a concrete example of the value of developing specialized proof checkers. Similar to the Lean Tutorial Games~\cite{bentkamp2023lean4game}, using abstractions over fully general-purpose theorem provers can help make soundness guarantees more accessible. We believe that building on established, general-purpose theorem provers is a pattern that can be replicated in other contexts, providing the same guarantees while still adhering to the desirable properties of a given language.

\section{Data Availability Statement}
All Rocq code, including both the human-audit file and the full implementation, and the full dataset of proofs we extracted, are available in the supplemental materials attached to our submission. The LLM prompts used for proof extraction are provided in the appendices. 

\section{AI Use Disclosure}
During the preparation of this manuscript, the authors used Claude Opus 5 to help with formatting the tables included in the appendices. Additionally, Scite~\cite{nicholson2021scite} and Gemini 3 Pro were used to help organize citations. All content generated by an LLM was thoroughly reviewed,
refined, and replaced as necessary by the authors to ensure accuracy and alignment with the paper’s intent. Lastly, the conversion of the original TypeScript checker to Rocq was assisted by GPT-5.6 Sol, Claude Opus 5, and Claude Fable 5.

\bibliographystyle{unsrtnat}
\citestyle{acmnumeric}
\bibliography{refs}

\appendix

\section{Semantics}\label{sec:semantics}

\cref{fig:semantics,fig:semantics-2} define the semantics of all 43 \Ghost statement forms, using helper predicates defined in \cref{fig:geocoq-defs,fig:semantics-helpers}.

% Macros: put these in the preamble next to \seg and \bet.
\newcommand*{\den}[1]{\llbracket #1 \rrbracket}
\newcommand*{\wf}{\mathsf{wf}}
\newcommand*{\nm}{\doteq}        % same name, compared as letters
\newcommand*{\nnm}{\not\doteq}
\newcommand*{\stmt}[1]{\texttt{#1}}

% ---------------------------------------------------------------------------
% GeoCoq's derived predicates.  Each is a Definition in GeoCoq's
% theories/Axioms/Definitions.v; Col is defined in the Tarski-plane
% definition already.
\begin{figure}
\small
\begin{align*}
\mathsf{BetS}(A,B,C) &\iff \bet{A}{B}{C} \land A \neq B \land B \neq C \\
\mathsf{Out}(P,A,B) &\iff A \neq P \land B \neq P \land (\bet{P}{A}{B} \lor \bet{P}{B}{A}) \\
\mathsf{Mid}(M,A,B) &\iff \bet{A}{M}{B} \land \seg{AM} \cong \seg{MB} \\
\mathsf{Per}(A,B,C) &\iff \exists C'.\ \mathsf{Mid}(B,C,C') \land \seg{AC} \cong \seg{AC'} \\
\mathsf{PerpAt}(X,A,B,C,D) &\iff A \neq B \land C \neq D \land \mathsf{Col}(X,A,B) \land \mathsf{Col}(X,C,D) \\
  &\qquad {} \land \forall U, V.\ \mathsf{Col}(U,A,B) \land \mathsf{Col}(V,C,D) \implies \mathsf{Per}(U,X,V) \\
\mathsf{Copl}(A,B,C,D) &\iff \exists X.\ (\mathsf{Col}(A,B,X) \land \mathsf{Col}(C,D,X)) \lor (\mathsf{Col}(A,C,X) \land \mathsf{Col}(B,D,X)) \\
  &\qquad {} \lor (\mathsf{Col}(A,D,X) \land \mathsf{Col}(B,C,X)) \\
\seg{AB} \parallel \seg{CD} &\iff (\mathsf{Copl}(A,B,C,D) \land \neg\exists X.\ \mathsf{Col}(X,A,B) \land \mathsf{Col}(X,C,D)) \\
  &\qquad {} \lor (A \neq B \land C \neq D \land \mathsf{Col}(A,C,D) \land \mathsf{Col}(B,C,D)) \\
\mathsf{TS}(A,B,P,Q) &\iff \neg\mathsf{Col}(P,A,B) \land \neg\mathsf{Col}(Q,A,B) \land \exists T.\ \mathsf{Col}(T,A,B) \land \bet{P}{T}{Q} \\
\mathsf{OS}(A,B,P,Q) &\iff \exists R.\ \mathsf{TS}(A,B,P,R) \land \mathsf{TS}(A,B,Q,R) \\
\angle ABC \cong \angle DEF &\iff A \neq B \land C \neq B \land D \neq E \land F \neq E \land \exists A', C', D', F'. \\
  &\qquad \bet{B}{A}{A'} \land \seg{AA'} \cong \seg{ED} \land \bet{B}{C}{C'} \land \seg{CC'} \cong \seg{EF} \\
  &\qquad {} \land \bet{E}{D}{D'} \land \seg{DD'} \cong \seg{BA} \land \bet{E}{F}{F'} \land \seg{FF'} \cong \seg{BC} \\
  &\qquad {} \land \seg{A'C'} \cong \seg{D'F'} \\
\mathsf{InAngle}(P,A,B,C) &\iff A \neq B \land C \neq B \land P \neq B \land \exists X.\ \bet{A}{X}{C} \land (X = B \lor \mathsf{Out}(B,X,P)) \\
\mathsf{SumA}(A,B,C,D,E,F,G,H,I) &\iff \exists J. \\
  &\qquad \angle CBJ \cong \angle DEF \land \neg\mathsf{OS}(B,C,A,J) \land \mathsf{Copl}(A,B,C,J) \land \angle ABJ \cong \angle GHI \\
\mathsf{SAMS}(A,B,C,D,E,F) &\iff A \neq B \land (\mathsf{Out}(E,D,F) \lor \neg\bet{A}{B}{C}) \\
  &\qquad {} \land \exists J.\ \angle CBJ \cong \angle DEF \land \neg\mathsf{OS}(B,C,A,J) \\
  &\qquad {} \land \neg\mathsf{TS}(A,B,C,J) \land \mathsf{Copl}(A,B,C,J) \\
\mathsf{SuppA}(A,B,C,D,E,F) &\iff A \neq B \land \exists A'.\ \bet{A}{B}{A'} \land \angle DEF \cong \angle CBA'
\end{align*}
\caption{Derived predicates from GeoCoq~\cite{geocoq}, defined from betweenness, congruence, and collinearity.}
\label{fig:geocoq-defs}
\end{figure}

% ---------------------------------------------------------------------------
% Audit.v: SegmentWellFormed ... IsInscribedAngle (the helpers above
% statementMeaning).
\begin{figure}
\small
\begin{align*}
\wf(\seg{AB}) &\iff A \neq B \\
\wf(\angle ABC) &\iff A \neq B \land C \neq B \\
\wf(\triangle ABC) &\iff A \neq B \land B \neq C \land C \neq A \land \neg\mathsf{Col}(A,B,C) \\
\wf(ABCD) &\iff A, B, C, D \text{ distinct} \land \neg\mathsf{Col}(A,B,C) \land \exists X.\ \mathsf{BetS}(A,X,C) \land \mathsf{BetS}(B,X,D) \\
\wf(\odot OR) &\iff O \neq R \\
\wf(\overset{\frown}{AB}_O) &\iff \seg{OA} \cong \seg{OB} \land \neg\mathsf{Col}(A,O,B) \\[1ex]
\triangle ABC \cong \triangle DEF &\iff \wf(\triangle ABC) \land \wf(\triangle DEF) \\
  &\qquad {} \land \seg{AB} \cong \seg{DE} \land \seg{BC} \cong \seg{EF} \land \seg{CA} \cong \seg{FD} \\
\triangle ABC \sim \triangle DEF &\iff \wf(\triangle ABC) \land \wf(\triangle DEF) \\
  &\qquad {} \land \angle CAB \cong \angle FDE \land \angle ABC \cong \angle DEF \land \angle BCA \cong \angle EFD \\[1ex]
\mathsf{Trap}(ABCD) &\iff \wf(ABCD) \land (\seg{AB} \parallel \seg{CD} \lor \seg{BC} \parallel \seg{DA}) \\
\mathsf{IsosTrap}(ABCD) &\iff \mathsf{Trap}(ABCD) \land \seg{AC} \cong \seg{BD} \\
\mathsf{Pgram}(ABCD) &\iff \wf(ABCD) \land \seg{AB} \parallel \seg{CD} \land \seg{BC} \parallel \seg{DA} \\[1ex]
\mathsf{OnC}(\odot OR, P) &\iff O \neq R \land \seg{OP} \cong \seg{OR} \\
\mathsf{Chord}(\odot OR, \seg{AB}) &\iff A \neq B \land \mathsf{OnC}(\odot OR, A) \land \mathsf{OnC}(\odot OR, B) \\
\mathsf{Meets}(\odot OR, V, X) &\iff \exists Y.\ \seg{OY} \cong \seg{OR} \land Y \neq V \land \mathsf{Out}(V, Y, X) \\[1ex]
\mathsf{Bisects}(\angle ABC, \seg{PQ}) &\iff (P \nm B \land \angle ABQ \cong \angle QBC) \lor (Q \nm B \land \angle ABP \cong \angle PBC) \\
\mathsf{SegBisects}(\seg{AB}, \seg{CD}, P) &\iff A \neq B \land \mathsf{Col}(A,B,P) \land \mathsf{Mid}(P,C,D)
\end{align*}
\caption{Helper predicates for the semantics in \cref{fig:semantics}. Note that $\triangle ABC \cong \triangle DEF$ pairs the vertices in the order written. $P \nm B$ compares names rather than points: it holds when $P$ and $B$ are the same letter.}
\label{fig:semantics-helpers}
\end{figure}

% ---------------------------------------------------------------------------
% Audit.v: declarationMeaning and statementMeaning, clause for clause.
\begin{figure}
\small
\begin{align*}
&\den{\stmt{seg:}\ s} = \wf(s) \qquad
\den{\stmt{ang:}\ a} = \wf(a) \qquad
\den{\stmt{tri:}\ t} = \wf(t) \\
&\den{\stmt{quad:}\ q} = \wf(q) \qquad
\den{\stmt{circ:}\ c} = \wf(c) \qquad
\den{\stmt{arc:}\ r} = \wf(r) \\[1ex]
&\den{\stmt{con\_seg}(\seg{AB}, \seg{CD})} = \seg{AB} \cong \seg{CD} \\
&\den{\stmt{ref\_seg}(\seg{AB}, \seg{CD})} = \seg{AB} \nm \seg{CD} \land \seg{AB} \cong \seg{CD} \\
&\den{\stmt{con\_ang}(\angle ABC, \angle DEF)} = \angle ABC \cong \angle DEF \\
&\den{\stmt{ref\_ang}(\angle ABC, \angle DEF)} = \angle ABC \nm \angle DEF \land \angle ABC \cong \angle DEF \\
&\den{\stmt{con\_tri\_ordered}(\triangle ABC, \triangle DEF)} = \triangle ABC \cong \triangle DEF \\
&\den{\stmt{con\_tri}(\triangle ABC, \triangle DEF)} = \exists (D', E', F') \in \mathrm{Perm}(D, E, F).\ \triangle ABC \cong \triangle D'E'F' \\
&\den{\stmt{sim\_tri}(\triangle ABC, \triangle DEF)} = \triangle ABC \sim \triangle DEF \\
&\den{\stmt{on\_line}(\seg{AB}, P)} = A \neq B \land \bet{A}{P}{B} \\
&\den{\stmt{intersect\_seg}(\seg{AB}, \seg{CD}, P)} = \mathsf{BetS}(A,P,B) \land \mathsf{BetS}(C,P,D) \\
&\den{\stmt{midpt}(\seg{AB}, M)} = \mathsf{Mid}(M,A,B) \\
&\den{\stmt{seg\_bisect}(\seg{AB}, \seg{CD}, P)} = \mathsf{SegBisects}(\seg{AB}, \seg{CD}, P) \\
&\den{\stmt{perp\_bisector}(\seg{AB}, \seg{CD}, P)} = \mathsf{SegBisects}(\seg{AB}, \seg{CD}, P) \land \mathsf{PerpAt}(P,A,B,C,D) \\
&\den{\stmt{ang\_bisect}(\angle ABC, \seg{PQ})} = \mathsf{Bisects}(\angle ABC, \seg{PQ}) \\
&\den{\stmt{para}(\seg{AB}, \seg{CD})} = \seg{AB} \parallel \seg{CD} \\
&\den{\stmt{perp}(\seg{AB}, \seg{CD}, P)} = \mathsf{PerpAt}(P,A,B,C,D) \\
&\den{\stmt{right}(\angle ABC)} = \wf(\angle ABC) \land \mathsf{Per}(A,B,C) \\
&\den{\stmt{con\_right}(\angle ABC, \angle DEF)} = \mathsf{Per}(A,B,C) \land \mathsf{Per}(D,E,F) \\
&\den{\stmt{supplementary}(\angle ABC, \angle DEF)} = \mathsf{SuppA}(A,B,C,D,E,F) \\
&\den{\stmt{complementary}(\angle ABC, \angle DEF)} = \exists X, Y, Z.\ \mathsf{Per}(X,Y,Z) \\
  &\qquad\quad {} \land \mathsf{SAMS}(A,B,C,D,E,F) \land \mathsf{SumA}(A,B,C,D,E,F,X,Y,Z) \\
&\den{\stmt{linear\_pair}(\angle ABC, \angle DEF)} = \wf(\angle ABC) \land \wf(\angle DEF) \land B = E \land {} \\
  &\qquad\quad ((\mathsf{Out}(B,A,D) \land \mathsf{BetS}(C,B,F)) \lor (\mathsf{Out}(B,A,F) \land \mathsf{BetS}(C,B,D)) \\
  &\qquad\quad {} \lor (\mathsf{Out}(B,C,D) \land \mathsf{BetS}(A,B,F)) \lor (\mathsf{Out}(B,C,F) \land \mathsf{BetS}(A,B,D))) \\
&\den{\stmt{isosceles}(\triangle ABC)} = \wf(\triangle ABC) \land (\seg{AB} \cong \seg{BC} \lor \seg{BC} \cong \seg{CA} \lor \seg{CA} \cong \seg{AB}) \\
&\den{\stmt{equilateral}(\triangle ABC)} = \wf(\triangle ABC) \land \seg{AB} \cong \seg{BC} \land \seg{BC} \cong \seg{CA} \\
&\den{\stmt{equiangular}(\triangle ABC)} = \wf(\triangle ABC) \land \angle CAB \cong \angle ABC \land \angle ABC \cong \angle BCA \\
&\den{\stmt{circumcenter}(P, \triangle ABC)} = \wf(\triangle ABC) \land \seg{PA} \cong \seg{PB} \land \seg{PB} \cong \seg{PC} \\
&\den{\stmt{incenter}(P, \triangle ABC)} = \wf(\triangle ABC) \land \mathsf{Bisects}(\angle CAB, \seg{AP}) \land \mathsf{Bisects}(\angle ABC, \seg{BP}) \\
  &\qquad\quad {} \land \mathsf{Bisects}(\angle BCA, \seg{CP}) \\
  &\qquad\quad {} \land \mathsf{InAngle}(P,C,A,B) \land \mathsf{InAngle}(P,A,B,C) \land \mathsf{InAngle}(P,B,C,A) \\
\end{align*}
\caption{The semantics of \Ghost's declarations and of its statements about segments, angles, and triangles (continued in \cref{fig:semantics-2}). Each letter in a clause stands for the point $\sigma$ assigns it, and we omit $\sigma$. The relation $\nm$ compares names rather than points, allowing a segment or angle to be read in either direction and a pair of angles in either order.}
\label{fig:semantics}
\end{figure}

\begin{figure}
\small
\begin{align*}
&\den{\stmt{proportion}(\seg{AB}, \seg{CD}, \seg{EF}, \seg{GH})} = \wf(\seg{AB}) \land \wf(\seg{CD}) \land \wf(\seg{EF}) \land \wf(\seg{GH}) \\
  &\qquad\quad {} \land \exists O, W, X, Y, Z.\ \seg{OW} \cong \seg{AB} \land \seg{OX} \cong \seg{CD} \land \seg{OY} \cong \seg{EF} \land \seg{OZ} \cong \seg{GH} \\
  &\qquad\quad {} \land \mathsf{Out}(O,W,X) \land \mathsf{Out}(O,Y,Z) \land \neg\mathsf{Col}(O,W,Y) \land \seg{WY} \parallel \seg{XZ} \\
&\den{\stmt{parallelogram}(ABCD)} = \mathsf{Pgram}(ABCD) \\
&\den{\stmt{rectangle}(ABCD)} = \mathsf{Pgram}(ABCD) \land \mathsf{Per}(D,A,B) \land \mathsf{Per}(A,B,C) \land \mathsf{Per}(B,C,D) \land \mathsf{Per}(C,D,A) \\
&\den{\stmt{rhombus}(ABCD)} = \mathsf{Pgram}(ABCD) \land \seg{AB} \cong \seg{BC} \land \seg{BC} \cong \seg{CD} \land \seg{CD} \cong \seg{DA} \\
&\den{\stmt{trapezoid\_premise}(ABCD, \seg{EF}, \seg{GH})} = \mathsf{Trap}(ABCD) \land \seg{EF} \parallel \seg{GH} \\
&\den{\stmt{isos\_trapezoid}(ABCD)} = \mathsf{IsosTrap}(ABCD) \\
&\den{\stmt{isos\_trapezoid\_premise}(ABCD, \seg{EF}, \seg{GH})} = \mathsf{IsosTrap}(ABCD) \land \seg{EF} \parallel \seg{GH} \\
&\den{\stmt{kite\_premise}(ABCD, \alpha, \beta)} = \wf(ABCD) \land ((\seg{AB} \cong \seg{DA} \land \seg{BC} \cong \seg{CD} \land \{\alpha, \beta\} \nm \{\angle ABC, \angle CDA\}) \\
  &\qquad\quad {} \lor (\seg{AB} \cong \seg{BC} \land \seg{CD} \cong \seg{DA} \land \{\alpha, \beta\} \nm \{\angle DAB, \angle BCD\})) \\
&\den{\stmt{transversal}(A, B, T_1, I_1, C, D, T_2, I_2)} = I_1 \neq I_2 \land (T_1 \nnm I_1 \land T_1 \nnm I_2 \implies \mathsf{BetS}(T_1, I_1, I_2)) \\
  &\qquad\quad {} \land (T_2 \nnm I_2 \land T_2 \nnm I_1 \implies \mathsf{BetS}(I_1, I_2, T_2)) \\
  &\qquad\quad {} \land \bet{A}{I_1}{B} \land A \neq B \land (A \nnm I_1 \implies A \neq I_1) \land (B \nnm I_1 \implies B \neq I_1) \\
  &\qquad\quad {} \land \bet{C}{I_2}{D} \land C \neq D \land (C \nnm I_2 \implies C \neq I_2) \land (D \nnm I_2 \implies D \neq I_2) \\
  &\qquad\quad {} \land (A \neq I_1 \land C \neq I_2 \implies \mathsf{OS}(I_1, I_2, A, C)) \land (A \neq I_1 \land D \neq I_2 \implies \mathsf{TS}(I_1, I_2, A, D)) \\
  &\qquad\quad {} \land (B \neq I_1 \land C \neq I_2 \implies \mathsf{TS}(I_1, I_2, B, C)) \land (B \neq I_1 \land D \neq I_2 \implies \mathsf{OS}(I_1, I_2, B, D)) \\
&\den{\stmt{on\_circle}(\odot OR, P)} = \den{\stmt{radius}(\odot OR, P)} = \mathsf{OnC}(\odot OR, P) \\
&\den{\stmt{chord}(\odot OR, \seg{AB})} = \mathsf{Chord}(\odot OR, \seg{AB}) \\
&\den{\stmt{diameter}(\odot OR, \seg{AB})} = \mathsf{Chord}(\odot OR, \seg{AB}) \land \bet{A}{O}{B} \\
&\den{\stmt{tangent}(\odot OR, \seg{AB}, P)} = A \neq B \land \mathsf{OnC}(\odot OR, P) \land \mathsf{Col}(A,B,P) \\
  &\qquad\quad {} \land \exists Q \in \{A, B\}.\ Q \neq P \land \mathsf{Per}(O,P,Q) \\
&\den{\stmt{center\_on\_line}(\odot OR, \seg{AB})} = O \neq R \land A \neq B \land \mathsf{Col}(A,B,O) \\
&\den{\stmt{inscribed\_angle}(\odot OR, \angle ABC)} = \mathsf{OnC}(\odot OR, B) \land \wf(\angle ABC) \\
  &\qquad\quad {} \land \mathsf{Meets}(\odot OR, B, A) \land \mathsf{Meets}(\odot OR, B, C) \\
&\den{\stmt{circ\_order}(\odot OR, P_0, \ldots, P_{n-1})} = n \geq 3 \land \textstyle\bigwedge_{i < n} \mathsf{OnC}(\odot OR, P_i) \land \bigwedge_{i < j < n} \bigwedge_{k, l < n;\ k, l \notin \{i, j\}} {} \\
  &\qquad\quad \begin{cases}
    \mathsf{OS}(P_i, P_j, P_k, P_l) & \text{if } (i < k < j) \Leftrightarrow (i < l < j) \\
    \mathsf{TS}(P_i, P_j, P_k, P_l) & \text{otherwise}
  \end{cases} \\
&\den{\stmt{con\_arc}(\overset{\frown}{AB}_O, \overset{\frown}{CD}_{O'})} = \wf(\overset{\frown}{AB}_O) \land \wf(\overset{\frown}{CD}_{O'}) \\
  &\qquad\quad {} \land \seg{OA} \cong \seg{O'C} \land \angle AOB \cong \angle CO'D
\end{align*}
\caption{The semantics of \Ghost's statements about proportions, quadrilaterals, transversals, and circles (continued from \cref{fig:semantics}). The arc $\overset{\frown}{AB}_O$, written \stmt{r\_OAB}, is the minor arc $AB$ of the circle centered at $O$.}
\label{fig:semantics-2}
\end{figure}

\clearpage
\section{Reasons}\label{sec:reasons}
% Generated from src/checker/grammar/defs/reasons.defs.ts
% Regenerate rather than editing by hand.
\providecommand*{\stmt}[1]{\texttt{#1}}

\begingroup\sloppy
\Cref{tab:reasons-1} to~\ref{tab:reasons-5} list all 89 reasons the \Ghost checker implements, each declared as \dslRsn{\texttt{name}}\texttt{(}$\varphi_1, \ldots, \varphi_k$\texttt{) -> }$\psi$. A step citing the reason as \dslRsn{\texttt{name}}\texttt{(}$i_1, \ldots, i_k$\texttt{)} must cite, in order, earlier steps $i_j$ that conclude a statement $\varphi_j$. The step may then conclude a statement $\psi$, with the meanings given in \cref{sec:semantics}; $\psi_1 \mathrel{|} \psi_2$ means the reason can conclude either. Arguments in square brackets, which come last, are diagram premises the checker consults. The checker finds these premises itself, so a step need not cite them.

Each reason's rule has a soundness lemma in Rocq showing that, under the meanings of \cref{sec:semantics}, the cited statements and the diagram premises imply the conclusion. These lemmas are provided in the supplemental materials.

\begin{table}
\footnotesize
\renewcommand{\arraystretch}{1.15}
\begin{tabular}{@{}p{0.6\linewidth}p{0.37\linewidth}@{}}
\toprule
\textbf{Reason} & \textbf{Title} \\
\midrule
\multicolumn{2}{@{}l}{\textit{General}} \\[0.2ex]
\raggedright\hangindent=1em \dslRsn{\texttt{given}}\texttt{(}\textit{premise}\texttt{)} \texttt{->} \textit{its statement} & \raggedright\textcolor{dslComment}{Given}\tabularnewline
\raggedright\hangindent=1em \dslRsn{\texttt{reflex}}\texttt{(}\texttt{)} \texttt{->} \dslSt{\stmt{ref\_seg}} | \dslSt{\stmt{ref\_ang}} & \raggedright\textcolor{dslComment}{Reflexive Property}\tabularnewline
\raggedright\hangindent=1em \dslRsn{\texttt{con\_seg\_transitive}}\texttt{(}\dslSt{\stmt{con\_seg}}, \dslSt{\stmt{con\_seg}}\texttt{)} \texttt{->} \dslSt{\stmt{con\_seg}} & \raggedright\textcolor{dslComment}{Transitive Property of Congruence (segments)}\tabularnewline
\raggedright\hangindent=1em \dslRsn{\texttt{con\_ang\_transitive}}\texttt{(}\dslSt{\stmt{con\_ang}}, \dslSt{\stmt{con\_ang}}\texttt{)} \texttt{->} \dslSt{\stmt{con\_ang}} & \raggedright\textcolor{dslComment}{Transitive Property of Congruence (angles)}\tabularnewline
\midrule
\multicolumn{2}{@{}l}{\textit{Triangle congruence}} \\[0.2ex]
\raggedright\hangindent=1em \dslRsn{\texttt{sas}}\texttt{(}\dslSt{\stmt{con\_seg}}$^{*}$, \dslSt{\stmt{con\_ang}}$^{*}$, \dslSt{\stmt{con\_seg}}$^{*}$, \texttt{[}\dslSt{\stmt{on\_line}}\texttt{]}\texttt{)} \texttt{->} \dslSt{\stmt{con\_tri}} & \raggedright\textcolor{dslComment}{SAS Triangle Congruence}\tabularnewline
\raggedright\hangindent=1em \dslRsn{\texttt{sss}}\texttt{(}\dslSt{\stmt{con\_seg}}$^{*}$, \dslSt{\stmt{con\_seg}}$^{*}$, \dslSt{\stmt{con\_seg}}$^{*}$, \texttt{[}\dslSt{\stmt{on\_line}}\texttt{]}\texttt{)} \texttt{->} \dslSt{\stmt{con\_tri}} & \raggedright\textcolor{dslComment}{SSS Triangle Congruence}\tabularnewline
\raggedright\hangindent=1em \dslRsn{\texttt{asa}}\texttt{(}\dslSt{\stmt{con\_ang}}$^{*}$, \dslSt{\stmt{con\_seg}}$^{*}$, \dslSt{\stmt{con\_ang}}$^{*}$, \texttt{[}\dslSt{\stmt{on\_line}}\texttt{]}\texttt{)} \texttt{->} \dslSt{\stmt{con\_tri}} & \raggedright\textcolor{dslComment}{ASA Triangle Congruence}\tabularnewline
\raggedright\hangindent=1em \dslRsn{\texttt{aas}}\texttt{(}\dslSt{\stmt{con\_ang}}$^{*}$, \dslSt{\stmt{con\_ang}}$^{*}$, \dslSt{\stmt{con\_seg}}$^{*}$, \texttt{[}\dslSt{\stmt{on\_line}}\texttt{]}\texttt{)} \texttt{->} \dslSt{\stmt{con\_tri}} & \raggedright\textcolor{dslComment}{AAS Triangle Congruence}\tabularnewline
\raggedright\hangindent=1em \dslRsn{\texttt{rhl}}\texttt{(}\dslSt{\stmt{con\_right}}, \dslSt{\stmt{con\_seg}}$^{*}$, \dslSt{\stmt{con\_seg}}$^{*}$, \texttt{[}\dslSt{\stmt{on\_line}}\texttt{]}\texttt{)} \texttt{->} \dslSt{\stmt{con\_tri}} & \raggedright\textcolor{dslComment}{RHL Triangle Congruence}\tabularnewline
\raggedright\hangindent=1em \dslRsn{\texttt{def\_con\_tri}}\texttt{(}\dslSt{\stmt{con\_seg}}, \dslSt{\stmt{con\_seg}}, \dslSt{\stmt{con\_seg}}, \dslSt{\stmt{con\_ang}}, \dslSt{\stmt{con\_ang}}, \dslSt{\stmt{con\_ang}}\texttt{)} \texttt{->} \dslSt{\stmt{con\_tri}} & \raggedright\textcolor{dslComment}{Def.\ Congruent Triangles}\tabularnewline
\raggedright\hangindent=1em \dslRsn{\texttt{cpctc}}\texttt{(}\dslSt{\stmt{con\_tri}}$^{*}$\texttt{)} \texttt{->} \dslSt{\stmt{con\_seg}} | \dslSt{\stmt{con\_ang}} & \raggedright\textcolor{dslComment}{Corresponding Parts of Congruent Triangles are Congruent (CPCTC)}\tabularnewline
\raggedright\hangindent=1em \dslRsn{\texttt{con\_tri\_transitive}}\texttt{(}\dslSt{\stmt{con\_tri}}$^{*}$, \dslSt{\stmt{con\_tri}}$^{*}$\texttt{)} \texttt{->} \dslSt{\stmt{con\_tri}} & \raggedright\textcolor{dslComment}{Transitive Property of Congruence (triangles)}\tabularnewline
\raggedright\hangindent=1em \dslRsn{\texttt{third\_angle}}\texttt{(}\dslSt{\stmt{con\_ang}}, \dslSt{\stmt{con\_ang}}\texttt{)} \texttt{->} \dslSt{\stmt{con\_ang}} & \raggedright\textcolor{dslComment}{Third Angle Theorem}\tabularnewline
\midrule
\multicolumn{2}{@{}l}{\textit{Special triangles}} \\[0.2ex]
\raggedright\hangindent=1em \dslRsn{\texttt{def\_isosceles}}\texttt{(}\dslSt{\stmt{con\_seg}}\texttt{)} \texttt{->} \dslSt{\stmt{isosceles}} & \raggedright\textcolor{dslComment}{Def.\ Isosceles Triangle}\tabularnewline
\raggedright\hangindent=1em \dslRsn{\texttt{base\_angle}}\texttt{(}\dslSt{\stmt{con\_seg}}\texttt{)} \texttt{->} \dslSt{\stmt{con\_ang}} & \raggedright\textcolor{dslComment}{Base Angle Theorem}\tabularnewline
\raggedright\hangindent=1em \dslRsn{\texttt{base\_angle\_conv}}\texttt{(}\dslSt{\stmt{con\_ang}}\texttt{)} \texttt{->} \dslSt{\stmt{con\_seg}} & \raggedright\textcolor{dslComment}{Base Angle Theorem (Converse)}\tabularnewline
\raggedright\hangindent=1em \dslRsn{\texttt{def\_equilateral}}\texttt{(}\dslSt{\stmt{con\_seg}}, \dslSt{\stmt{con\_seg}}, \dslSt{\stmt{con\_seg}}\texttt{)} \texttt{->} \dslSt{\stmt{equilateral}} & \raggedright\textcolor{dslComment}{Def.\ Equilateral}\tabularnewline
\raggedright\hangindent=1em \dslRsn{\texttt{def\_equiangular}}\texttt{(}\dslSt{\stmt{con\_ang}}, \dslSt{\stmt{con\_ang}}, \dslSt{\stmt{con\_ang}}\texttt{)} \texttt{->} \dslSt{\stmt{equiangular}} & \raggedright\textcolor{dslComment}{Def.\ Equiangular}\tabularnewline
\raggedright\hangindent=1em \dslRsn{\texttt{equilat\_equiang}}\texttt{(}\dslSt{\stmt{equilateral}}\texttt{)} \texttt{->} \dslSt{\stmt{equiangular}} & \raggedright\textcolor{dslComment}{Equilateral Triangle Theorem}\tabularnewline
\raggedright\hangindent=1em \dslRsn{\texttt{equiang\_equilat}}\texttt{(}\dslSt{\stmt{equiangular}}\texttt{)} \texttt{->} \dslSt{\stmt{equilateral}} & \raggedright\textcolor{dslComment}{Equiangular Triangle Theorem}\tabularnewline
\midrule
\multicolumn{2}{@{}l}{\textit{Triangle similarity}} \\[0.2ex]
\raggedright\hangindent=1em \dslRsn{\texttt{aa\_sim}}\texttt{(}\dslSt{\stmt{con\_ang}}$^{*}$, \dslSt{\stmt{con\_ang}}$^{*}$\texttt{)} \texttt{->} \dslSt{\stmt{sim\_tri}} & \raggedright\textcolor{dslComment}{AA Triangle Similarity}\tabularnewline
\raggedright\hangindent=1em \dslRsn{\texttt{sss\_sim}}\texttt{(}\dslSt{\stmt{proportion}}, \dslSt{\stmt{proportion}}\texttt{)} \texttt{->} \dslSt{\stmt{sim\_tri}} & \raggedright\textcolor{dslComment}{SSS Triangle Similarity}\tabularnewline
\raggedright\hangindent=1em \dslRsn{\texttt{sas\_sim}}\texttt{(}\dslSt{\stmt{proportion}}, \dslSt{\stmt{con\_ang}}$^{*}$\texttt{)} \texttt{->} \dslSt{\stmt{sim\_tri}} & \raggedright\textcolor{dslComment}{SAS Triangle Similarity}\tabularnewline
\raggedright\hangindent=1em \dslRsn{\texttt{castc}}\texttt{(}\dslSt{\stmt{sim\_tri}}\texttt{)} \texttt{->} \dslSt{\stmt{con\_ang}} & \raggedright\textcolor{dslComment}{Corresponding Angles in Similar Triangles are Congruent (CASTC)}\tabularnewline
\raggedright\hangindent=1em \dslRsn{\texttt{sim\_tri\_transitive}}\texttt{(}\dslSt{\stmt{sim\_tri}}, \dslSt{\stmt{sim\_tri}}\texttt{)} \texttt{->} \dslSt{\stmt{sim\_tri}} & \raggedright\textcolor{dslComment}{Transitive Property of Similarity}\tabularnewline
\midrule
\multicolumn{2}{@{}l}{\textit{Perpendicular lines}} \\[0.2ex]
\raggedright\hangindent=1em \dslRsn{\texttt{def\_perp}}\texttt{(}\dslSt{\stmt{right}}, \texttt{[}\dslSt{\stmt{on\_line}}\texttt{]}\texttt{)} \texttt{->} \dslSt{\stmt{perp}} & \raggedright\textcolor{dslComment}{Def.\ Perpendicular Lines}\tabularnewline
\raggedright\hangindent=1em \dslRsn{\texttt{def\_con\_right}}\texttt{(}\dslSt{\stmt{right}}, \dslSt{\stmt{right}}\texttt{)} \texttt{->} \dslSt{\stmt{con\_ang}} | \dslSt{\stmt{con\_right}} & \raggedright\textcolor{dslComment}{Congruent Right Angles}\tabularnewline
\raggedright\hangindent=1em \dslRsn{\texttt{perp\_con\_ang}}\texttt{(}\dslSt{\stmt{perp}}\texttt{)} \texttt{->} \dslSt{\stmt{con\_ang}} | \dslSt{\stmt{con\_right}} & \raggedright\textcolor{dslComment}{Perpendicular Adjacent Angles}\tabularnewline
\raggedright\hangindent=1em \dslRsn{\texttt{perp\_bisector}}\texttt{(}\dslSt{\stmt{perp}}, \dslSt{\stmt{midpt}}\texttt{)} \texttt{->} \dslSt{\stmt{con\_seg}} & \raggedright\textcolor{dslComment}{Def.\ Perpendicular Bisector}\tabularnewline
\raggedright\hangindent=1em \dslRsn{\texttt{perp\_transversal}}\texttt{(}\dslSt{\stmt{perp}}, \dslSt{\stmt{para}}, \texttt{[}\dslSt{\stmt{transversal}}\texttt{]}\texttt{)} \texttt{->} \dslSt{\stmt{perp}} & \raggedright\textcolor{dslComment}{Perpendicular Transversal Theorem}\tabularnewline
\bottomrule
\end{tabular}
\caption{The reasons of \Ghost. Bracketed arguments are diagram premises that the checker auto-fills. A starred argument $\varphi^{*}$ accepts a cited step that concludes $\varphi$ or a more specific statement implying $\varphi$. Here, \dslSt{\stmt{con\_seg}}$^{*}$ accepts \dslSt{\stmt{con\_seg}} or \dslSt{\stmt{ref\_seg}}; \dslSt{\stmt{con\_ang}}$^{*}$ accepts \dslSt{\stmt{con\_ang}}, \dslSt{\stmt{ref\_ang}}, or \dslSt{\stmt{con\_right}}; \dslSt{\stmt{con\_tri}}$^{*}$ accepts \dslSt{\stmt{con\_tri}} or \dslSt{\stmt{con\_tri\_ordered}}.}
\label{tab:reasons-1}
\end{table}

\begin{table}
\footnotesize
\renewcommand{\arraystretch}{1.15}
\begin{tabular}{@{}p{0.6\linewidth}p{0.37\linewidth}@{}}
\toprule
\textbf{Reason} & \textbf{Title} \\
\midrule
\multicolumn{2}{@{}l}{\textit{Segments and angles}} \\[0.2ex]
\raggedright\hangindent=1em \dslRsn{\texttt{def\_midpt}}\texttt{(}\dslSt{\stmt{midpt}}\texttt{)} \texttt{->} \dslSt{\stmt{con\_seg}} & \raggedright\textcolor{dslComment}{Def.\ Midpoint}\tabularnewline
\raggedright\hangindent=1em \dslRsn{\texttt{midpt\_conv}}\texttt{(}\dslSt{\stmt{con\_seg}}, \texttt{[}\dslSt{\stmt{on\_line}} | \dslSt{\stmt{intersect\_seg}}\texttt{]}\texttt{)} \texttt{->} \dslSt{\stmt{midpt}} & \raggedright\textcolor{dslComment}{Def.\ Midpoint (Converse)}\tabularnewline
\raggedright\hangindent=1em \dslRsn{\texttt{def\_ang\_bisect}}\texttt{(}\dslSt{\stmt{ang\_bisect}}\texttt{)} \texttt{->} \dslSt{\stmt{con\_ang}} & \raggedright\textcolor{dslComment}{Def.\ Angle Bisector}\tabularnewline
\raggedright\hangindent=1em \dslRsn{\texttt{ang\_bisect\_conv}}\texttt{(}\dslSt{\stmt{con\_ang}}\texttt{)} \texttt{->} \dslSt{\stmt{ang\_bisect}} & \raggedright\textcolor{dslComment}{Def.\ Angle Bisector (Converse)}\tabularnewline
\raggedright\hangindent=1em \dslRsn{\texttt{vert\_ang}}\texttt{(}\texttt{[}\dslSt{\stmt{intersect\_seg}}\texttt{]}\texttt{)} \texttt{->} \dslSt{\stmt{con\_ang}} & \raggedright\textcolor{dslComment}{Vertical Angles Theorem}\tabularnewline
\raggedright\hangindent=1em \dslRsn{\texttt{def\_linear\_pair}}\texttt{(}\dslSt{\stmt{linear\_pair}}\texttt{)} \texttt{->} \dslSt{\stmt{supplementary}} & \raggedright\textcolor{dslComment}{Def.\ Linear Pair}\tabularnewline
\raggedright\hangindent=1em \dslRsn{\texttt{linear\_pair\_conv}}\texttt{(}\dslSt{\stmt{supplementary}}, \texttt{[}\dslSt{\stmt{on\_line}}\texttt{]}\texttt{)} \texttt{->} \dslSt{\stmt{linear\_pair}} & \raggedright\textcolor{dslComment}{Def.\ Linear Pair (Converse)}\tabularnewline
\raggedright\hangindent=1em \dslRsn{\texttt{con\_supplements\_same}}\texttt{(}\dslSt{\stmt{supplementary}}, \dslSt{\stmt{supplementary}}\texttt{)} \texttt{->} \dslSt{\stmt{con\_ang}} & \raggedright\textcolor{dslComment}{Supplements of the Same Angle}\tabularnewline
\raggedright\hangindent=1em \dslRsn{\texttt{con\_supplements}}\texttt{(}\dslSt{\stmt{supplementary}}, \dslSt{\stmt{supplementary}}, \dslSt{\stmt{con\_ang}}\texttt{)} \texttt{->} \dslSt{\stmt{con\_ang}} & \raggedright\textcolor{dslComment}{Supplements of Congruent Angles}\tabularnewline
\raggedright\hangindent=1em \dslRsn{\texttt{supp\_transitive}}\texttt{(}\dslSt{\stmt{supplementary}}, \dslSt{\stmt{con\_ang}}\texttt{)} \texttt{->} \dslSt{\stmt{supplementary}} & \raggedright\textcolor{dslComment}{Supplement Substitution}\tabularnewline
\raggedright\hangindent=1em \dslRsn{\texttt{con\_complements\_same}}\texttt{(}\dslSt{\stmt{complementary}}, \dslSt{\stmt{complementary}}\texttt{)} \texttt{->} \dslSt{\stmt{con\_ang}} & \raggedright\textcolor{dslComment}{Complements of the Same Angle}\tabularnewline
\raggedright\hangindent=1em \dslRsn{\texttt{con\_complements}}\texttt{(}\dslSt{\stmt{complementary}}, \dslSt{\stmt{complementary}}, \dslSt{\stmt{con\_ang}}\texttt{)} \texttt{->} \dslSt{\stmt{con\_ang}} & \raggedright\textcolor{dslComment}{Complements of Congruent Angles}\tabularnewline
\midrule
\multicolumn{2}{@{}l}{\textit{Parallel lines}} \\[0.2ex]
\raggedright\hangindent=1em \dslRsn{\texttt{altint}}\texttt{(}\dslSt{\stmt{para}}, \texttt{[}\dslSt{\stmt{transversal}}\texttt{]}\texttt{)} \texttt{->} \dslSt{\stmt{con\_ang}} & \raggedright\textcolor{dslComment}{Alternate Interior Angles Theorem}\tabularnewline
\raggedright\hangindent=1em \dslRsn{\texttt{altint\_conv}}\texttt{(}\dslSt{\stmt{con\_ang}}, \texttt{[}\dslSt{\stmt{transversal}}\texttt{]}\texttt{)} \texttt{->} \dslSt{\stmt{para}} & \raggedright\textcolor{dslComment}{Alternate Interior Angles (Converse)}\tabularnewline
\raggedright\hangindent=1em \dslRsn{\texttt{altext}}\texttt{(}\dslSt{\stmt{para}}, \texttt{[}\dslSt{\stmt{transversal}}\texttt{]}\texttt{)} \texttt{->} \dslSt{\stmt{con\_ang}} & \raggedright\textcolor{dslComment}{Alternate Exterior Angles Theorem}\tabularnewline
\raggedright\hangindent=1em \dslRsn{\texttt{altext\_conv}}\texttt{(}\dslSt{\stmt{con\_ang}}, \texttt{[}\dslSt{\stmt{transversal}}\texttt{]}\texttt{)} \texttt{->} \dslSt{\stmt{para}} & \raggedright\textcolor{dslComment}{Alternate Exterior Angles (Converse)}\tabularnewline
\raggedright\hangindent=1em \dslRsn{\texttt{corresp\_ang}}\texttt{(}\dslSt{\stmt{para}}, \texttt{[}\dslSt{\stmt{transversal}}\texttt{]}\texttt{)} \texttt{->} \dslSt{\stmt{con\_ang}} & \raggedright\textcolor{dslComment}{Corresponding Angles}\tabularnewline
\raggedright\hangindent=1em \dslRsn{\texttt{corresp\_ang\_conv}}\texttt{(}\dslSt{\stmt{con\_ang}}, \texttt{[}\dslSt{\stmt{transversal}}\texttt{]}\texttt{)} \texttt{->} \dslSt{\stmt{para}} & \raggedright\textcolor{dslComment}{Corresponding Angles (Converse)}\tabularnewline
\raggedright\hangindent=1em \dslRsn{\texttt{sameside\_ang}}\texttt{(}\dslSt{\stmt{para}}, \texttt{[}\dslSt{\stmt{transversal}}\texttt{]}\texttt{)} \texttt{->} \dslSt{\stmt{supplementary}} & \raggedright\textcolor{dslComment}{Same Side Interior Angles Theorem}\tabularnewline
\raggedright\hangindent=1em \dslRsn{\texttt{sameside\_ang\_conv}}\texttt{(}\dslSt{\stmt{supplementary}}, \texttt{[}\dslSt{\stmt{transversal}}\texttt{]}\texttt{)} \texttt{->} \dslSt{\stmt{para}} & \raggedright\textcolor{dslComment}{Same Side Interior Angles (Converse)}\tabularnewline
\raggedright\hangindent=1em \dslRsn{\texttt{para\_transitive}}\texttt{(}\dslSt{\stmt{para}}, \dslSt{\stmt{para}}\texttt{)} \texttt{->} \dslSt{\stmt{para}} & \raggedright\textcolor{dslComment}{Transitive Property of Parallel Lines}\tabularnewline
\midrule
\multicolumn{2}{@{}l}{\textit{Parallelograms}} \\[0.2ex]
\raggedright\hangindent=1em \dslRsn{\texttt{def\_parallelogram}}\texttt{(}\dslSt{\stmt{para}}, \dslSt{\stmt{para}}\texttt{)} \texttt{->} \dslSt{\stmt{parallelogram}} & \raggedright\textcolor{dslComment}{Def.\ Parallelogram}\tabularnewline
\raggedright\hangindent=1em \dslRsn{\texttt{pgram\_opp\_sides}}\texttt{(}\dslSt{\stmt{parallelogram}}$^{*}$\texttt{)} \texttt{->} \dslSt{\stmt{con\_seg}} & \raggedright\textcolor{dslComment}{Parallelogram Opposite Sides}\tabularnewline
\raggedright\hangindent=1em \dslRsn{\texttt{pgram\_opp\_sides\_conv}}\texttt{(}\dslSt{\stmt{con\_seg}}, \dslSt{\stmt{con\_seg}}\texttt{)} \texttt{->} \dslSt{\stmt{parallelogram}} & \raggedright\textcolor{dslComment}{Parallelogram Opposite Sides (Converse)}\tabularnewline
\raggedright\hangindent=1em \dslRsn{\texttt{pgram\_opp\_angs}}\texttt{(}\dslSt{\stmt{parallelogram}}$^{*}$\texttt{)} \texttt{->} \dslSt{\stmt{con\_ang}} & \raggedright\textcolor{dslComment}{Parallelogram Opposite Angles}\tabularnewline
\raggedright\hangindent=1em \dslRsn{\texttt{pgram\_opp\_angs\_conv}}\texttt{(}\dslSt{\stmt{con\_ang}}, \dslSt{\stmt{con\_ang}}\texttt{)} \texttt{->} \dslSt{\stmt{parallelogram}} & \raggedright\textcolor{dslComment}{Parallelogram Opposite Angles (Converse)}\tabularnewline
\raggedright\hangindent=1em \dslRsn{\texttt{pgram\_opp\_side\_para}}\texttt{(}\dslSt{\stmt{con\_seg}}, \dslSt{\stmt{para}}\texttt{)} \texttt{->} \dslSt{\stmt{parallelogram}} & \raggedright\textcolor{dslComment}{Parallelogram Opposite Side Parallel}\tabularnewline
\raggedright\hangindent=1em \dslRsn{\texttt{pgram\_consec\_angs}}\texttt{(}\dslSt{\stmt{parallelogram}}$^{*}$\texttt{)} \texttt{->} \dslSt{\stmt{supplementary}} & \raggedright\textcolor{dslComment}{Parallelogram Consecutive Angles}\tabularnewline
\raggedright\hangindent=1em \dslRsn{\texttt{pgram\_consec\_angs\_conv}}\texttt{(}\dslSt{\stmt{supplementary}}, \dslSt{\stmt{supplementary}}\texttt{)} \texttt{->} \dslSt{\stmt{parallelogram}} & \raggedright\textcolor{dslComment}{Parallelogram Consecutive Angles (Converse)}\tabularnewline
\raggedright\hangindent=1em \dslRsn{\texttt{pgram\_diag\_bisect}}\texttt{(}\dslSt{\stmt{parallelogram}}$^{*}$, \texttt{[}\dslSt{\stmt{intersect\_seg}}\texttt{]}\texttt{)} \texttt{->} \dslSt{\stmt{seg\_bisect}} & \raggedright\textcolor{dslComment}{Parallelogram Diagonal Bisect}\tabularnewline
\raggedright\hangindent=1em \dslRsn{\texttt{pgram\_diag\_bisect\_conv}}\texttt{(}\dslSt{\stmt{seg\_bisect}}, \dslSt{\stmt{seg\_bisect}}\texttt{)} \texttt{->} \dslSt{\stmt{parallelogram}} & \raggedright\textcolor{dslComment}{Parallelogram Diagonal Bisect (Converse)}\tabularnewline
\bottomrule
\end{tabular}
\caption{The reasons of \Ghost (continued). Bracketed arguments are diagram premises. A starred argument $\varphi^{*}$ accepts a cited step that concludes $\varphi$ or a more specific statement implying $\varphi$. Here, \dslSt{\stmt{con\_ang}}$^{*}$ accepts \dslSt{\stmt{con\_ang}}, \dslSt{\stmt{ref\_ang}}, or \dslSt{\stmt{con\_right}}; \dslSt{\stmt{parallelogram}}$^{*}$ accepts \dslSt{\stmt{parallelogram}}, \dslSt{\stmt{rhombus}}, or \dslSt{\stmt{rectangle}}.}
\label{tab:reasons-2}
\end{table}

\begin{table}
\footnotesize
\renewcommand{\arraystretch}{1.15}
\begin{tabular}{@{}p{0.6\linewidth}p{0.37\linewidth}@{}}
\toprule
\textbf{Reason} & \textbf{Title} \\
\midrule
\multicolumn{2}{@{}l}{\textit{Rectangles and rhombi}} \\[0.2ex]
\raggedright\hangindent=1em \dslRsn{\texttt{rectangle}}\texttt{(}\dslSt{\stmt{rectangle}}\texttt{)} \texttt{->} \dslSt{\stmt{con\_right}} | \dslSt{\stmt{con\_ang}} | \dslSt{\stmt{con\_seg}} & \raggedright\textcolor{dslComment}{Def.\ Rectangle}\tabularnewline
\raggedright\hangindent=1em \dslRsn{\texttt{rectangle\_pgram}}\texttt{(}\dslSt{\stmt{rectangle}}\texttt{)} \texttt{->} \dslSt{\stmt{parallelogram}} & \raggedright\textcolor{dslComment}{Rectangle Is a Parallelogram}\tabularnewline
\raggedright\hangindent=1em \dslRsn{\texttt{rect\_diag\_con}}\texttt{(}\dslSt{\stmt{rectangle}}\texttt{)} \texttt{->} \dslSt{\stmt{con\_seg}} & \raggedright\textcolor{dslComment}{Rectangle Diagonal Congruence}\tabularnewline
\raggedright\hangindent=1em \dslRsn{\texttt{rect\_diag\_con\_conv}}\texttt{(}\dslSt{\stmt{con\_seg}}, \dslSt{\stmt{parallelogram}}$^{*}$\texttt{)} \texttt{->} \dslSt{\stmt{rectangle}} & \raggedright\textcolor{dslComment}{Rectangle Diagonal Congruence (Converse)}\tabularnewline
\raggedright\hangindent=1em \dslRsn{\texttt{rect\_pgram\_ang}}\texttt{(}\dslSt{\stmt{right}}, \dslSt{\stmt{parallelogram}}$^{*}$\texttt{)} \texttt{->} \dslSt{\stmt{rectangle}} & \raggedright\textcolor{dslComment}{Rectangle Parallelogram Angle}\tabularnewline
\raggedright\hangindent=1em \dslRsn{\texttt{rhombus}}\texttt{(}\dslSt{\stmt{rhombus}}\texttt{)} \texttt{->} \dslSt{\stmt{con\_seg}} & \raggedright\textcolor{dslComment}{Def.\ Rhombus}\tabularnewline
\raggedright\hangindent=1em \dslRsn{\texttt{rhombus\_pgram}}\texttt{(}\dslSt{\stmt{rhombus}}\texttt{)} \texttt{->} \dslSt{\stmt{parallelogram}} & \raggedright\textcolor{dslComment}{Rhombus Is a Parallelogram}\tabularnewline
\raggedright\hangindent=1em \dslRsn{\texttt{rhombus\_consec\_sides}}\texttt{(}\dslSt{\stmt{parallelogram}}$^{*}$, \dslSt{\stmt{con\_seg}}\texttt{)} \texttt{->} \dslSt{\stmt{rhombus}} & \raggedright\textcolor{dslComment}{Rhombus Consecutive Sides}\tabularnewline
\raggedright\hangindent=1em \dslRsn{\texttt{rhombus\_diag\_perp}}\texttt{(}\dslSt{\stmt{rhombus}}, \texttt{[}\dslSt{\stmt{intersect\_seg}}\texttt{]}\texttt{)} \texttt{->} \dslSt{\stmt{perp}} & \raggedright\textcolor{dslComment}{Rhombus Diagonal Perpendicularity}\tabularnewline
\raggedright\hangindent=1em \dslRsn{\texttt{rhombus\_diag\_perp\_conv}}\texttt{(}\dslSt{\stmt{perp}}, \dslSt{\stmt{parallelogram}}$^{*}$\texttt{)} \texttt{->} \dslSt{\stmt{rhombus}} & \raggedright\textcolor{dslComment}{Rhombus Diagonal Perpendicularity (Converse)}\tabularnewline
\raggedright\hangindent=1em \dslRsn{\texttt{rhombus\_opp\_bisect}}\texttt{(}\dslSt{\stmt{rhombus}}, \texttt{[}\dslSt{\stmt{on\_line}}\texttt{]}\texttt{)} \texttt{->} \dslSt{\stmt{ang\_bisect}} & \raggedright\textcolor{dslComment}{Rhombus Opposite Diagonal Bisect}\tabularnewline
\raggedright\hangindent=1em \dslRsn{\texttt{rhombus\_opp\_bisect\_conv}}\texttt{(}\dslSt{\stmt{ang\_bisect}}, \dslSt{\stmt{ang\_bisect}}, \dslSt{\stmt{parallelogram}}$^{*}$\texttt{)} \texttt{->} \dslSt{\stmt{rhombus}} & \raggedright\textcolor{dslComment}{Rhombus Opposite Diagonal Bisect (Converse)}\tabularnewline
\midrule
\multicolumn{2}{@{}l}{\textit{Kites and trapezoids}} \\[0.2ex]
\raggedright\hangindent=1em \dslRsn{\texttt{kite\_diag\_perp}}\texttt{(}\dslSt{\stmt{kite\_premise}}, \texttt{[}\dslSt{\stmt{intersect\_seg}}\texttt{]}\texttt{)} \texttt{->} \dslSt{\stmt{perp}} & \raggedright\textcolor{dslComment}{Kite Diagonal Perpendicularity}\tabularnewline
\raggedright\hangindent=1em \dslRsn{\texttt{kite\_opp\_con\_ang}}\texttt{(}\dslSt{\stmt{kite\_premise}}\texttt{)} \texttt{->} \dslSt{\stmt{con\_ang}} & \raggedright\textcolor{dslComment}{Kite Opposite Congruent Angles}\tabularnewline
\raggedright\hangindent=1em \dslRsn{\texttt{isos\_trap\_base\_angs}}\texttt{(}\dslSt{\stmt{con\_ang}}, \dslSt{\stmt{trapezoid\_premise}}\texttt{)} \texttt{->} \dslSt{\stmt{isos\_trapezoid}} & \raggedright\textcolor{dslComment}{Trapezoid with Congruent Base Angle}\tabularnewline
\raggedright\hangindent=1em \dslRsn{\texttt{isos\_trap\_base\_angs\_conv}}\texttt{(}\dslSt{\stmt{isos\_trapezoid\_premise}}\texttt{)} \texttt{->} \dslSt{\stmt{con\_ang}} & \raggedright\textcolor{dslComment}{Isosceles Trapezoid Base Angles}\tabularnewline
\raggedright\hangindent=1em \dslRsn{\texttt{isos\_trap\_con\_diags}}\texttt{(}\dslSt{\stmt{con\_seg}}, \dslSt{\stmt{trapezoid\_premise}}\texttt{)} \texttt{->} \dslSt{\stmt{isos\_trapezoid}} & \raggedright\textcolor{dslComment}{Isosceles Trapezoid Congruent Diagonals}\tabularnewline
\midrule
\multicolumn{2}{@{}l}{\textit{Circles}} \\[0.2ex]
\raggedright\hangindent=1em \dslRsn{\texttt{def\_radius}}\texttt{(}\dslSt{\stmt{radius}}\texttt{)} \texttt{->} \dslSt{\stmt{con\_seg}} & \raggedright\textcolor{dslComment}{Def.\ Radius}\tabularnewline
\raggedright\hangindent=1em \dslRsn{\texttt{def\_radius\_conv}}\texttt{(}\dslSt{\stmt{center\_on\_line}}, \texttt{[}\dslSt{\stmt{on\_circle}}\texttt{]}\texttt{)} \texttt{->} \dslSt{\stmt{radius}} & \raggedright\textcolor{dslComment}{Def.\ Radius (Converse)}\tabularnewline
\raggedright\hangindent=1em \dslRsn{\texttt{tangent\_perp}}\texttt{(}\dslSt{\stmt{tangent}}, \dslSt{\stmt{radius}}\texttt{)} \texttt{->} \dslSt{\stmt{perp}} & \raggedright\textcolor{dslComment}{Tangent Perpendicularity}\tabularnewline
\raggedright\hangindent=1em \dslRsn{\texttt{tangent\_perp\_conv}}\texttt{(}\dslSt{\stmt{perp}}, \dslSt{\stmt{radius}}\texttt{)} \texttt{->} \dslSt{\stmt{tangent}} & \raggedright\textcolor{dslComment}{Tangent Perpendicularity (Converse)}\tabularnewline
\raggedright\hangindent=1em \dslRsn{\texttt{con\_tangents\_ext}}\texttt{(}\dslSt{\stmt{tangent}}, \dslSt{\stmt{tangent}}\texttt{)} \texttt{->} \dslSt{\stmt{con\_seg}} & \raggedright\textcolor{dslComment}{Congruent Tangents from External Point}\tabularnewline
\raggedright\hangindent=1em \dslRsn{\texttt{radius\_chord\_bisect}}\texttt{(}\dslSt{\stmt{perp}}, \dslSt{\stmt{radius}}, \dslSt{\stmt{chord}}\texttt{)} \texttt{->} \dslSt{\stmt{seg\_bisect}} & \raggedright\textcolor{dslComment}{Radius Chord Bisect}\tabularnewline
\raggedright\hangindent=1em \dslRsn{\texttt{chord\_bisect\_conv}}\texttt{(}\dslSt{\stmt{perp\_bisector}}, \dslSt{\stmt{chord}}\texttt{)} \texttt{->} \dslSt{\stmt{center\_on\_line}} & \raggedright\textcolor{dslComment}{Chord Bisector (Converse)}\tabularnewline
\raggedright\hangindent=1em \dslRsn{\texttt{con\_chords\_intersect\_arcs}}\texttt{(}\dslSt{\stmt{con\_arc}}\texttt{)} \texttt{->} \dslSt{\stmt{con\_seg}} & \raggedright\textcolor{dslComment}{Congruent Chords and Intersecting Arcs}\tabularnewline
\raggedright\hangindent=1em \dslRsn{\texttt{inscribed\_semi}}\texttt{(}\dslSt{\stmt{inscribed\_angle}}, \dslSt{\stmt{diameter}}, \texttt{[}\dslSt{\stmt{circ\_order}}\texttt{]}\texttt{)} \texttt{->} \dslSt{\stmt{right}} & \raggedright\textcolor{dslComment}{Inscribed Angle (Semicircle)}\tabularnewline
\raggedright\hangindent=1em \dslRsn{\texttt{con\_inscribed\_angs}}\texttt{(}\dslSt{\stmt{inscribed\_angle}}, \dslSt{\stmt{inscribed\_angle}}, \texttt{[}\dslSt{\stmt{circ\_order}}\texttt{]}\texttt{)} \texttt{->} \dslSt{\stmt{con\_ang}} & \raggedright\textcolor{dslComment}{Congruent Inscribed Angles}\tabularnewline
\raggedright\hangindent=1em \dslRsn{\texttt{supp\_inscribed\_angs}}\texttt{(}\dslSt{\stmt{inscribed\_angle}}, \dslSt{\stmt{inscribed\_angle}}, \texttt{[}\dslSt{\stmt{circ\_order}}\texttt{]}\texttt{)} \texttt{->} \dslSt{\stmt{supplementary}} & \raggedright\textcolor{dslComment}{Supplementary Inscribed Angles}\tabularnewline
\bottomrule
\end{tabular}
\caption{The reasons of \Ghost (continued). Bracketed arguments are diagram premises. A starred argument $\varphi^{*}$ accepts a cited step that concludes $\varphi$ or a more specific statement implying $\varphi$. Here, \dslSt{\stmt{parallelogram}}$^{*}$ accepts \dslSt{\stmt{parallelogram}}, \dslSt{\stmt{rhombus}}, or \dslSt{\stmt{rectangle}}.}
\label{tab:reasons-5}
\end{table}
\endgroup

\clearpage
\section{Prompts}\label{sec:prompts}

All prompts in this appendix were run using OpenAI’s GPT-5.5 model~\cite{openai2026gpt55}.

\subsection{Diagram bounding box detection prompt}\label{sec:crop-diagram-prompt}
\begin{promptblock}
You are locating geometry diagrams inside rendered textbook PDF pages.

The proof-extraction stage produced these items:

{items_json}

For every item whose status is "extractable", locate the single main geometry diagram used by that proof. Match the diagram using the proof title, point labels, givens, and goal; do not select a nearby diagram from another exercise.

This is the first, generous localization pass. A second vision agent will make the final tight crop. Your priority is to include the entire correct diagram without clipping any part of it. It is acceptable for this first box to contain nearby whitespace or a small amount of neighboring text.

Return JSON only:
{
  "diagrams": [
    {
      "item_index": 0,
      "status": "found" or "none",
      "page": 1,
      "bbox": [x_min, y_min, x_max, y_max],
      "reason": ""
    }
  ]
}

Bounding-box rules:
- Coordinates use the displayed page image with top-left origin.
- Normalize every coordinate to the range 0 to 1000.
- Find the outermost visible geometry mark before choosing the box.
- Include the complete drawing: all vertices, segments, rays, extended lines, circles, arrowheads, congruence marks, angle marks, variable labels, point labels, and line names.
- Choose a separate generous margin for each diagram based on its label size, line thickness, and nearby content.
- No geometry line, arrowhead, point label, or line name may touch or cross a bounding-box edge.
- For parallel-line diagrams, include both complete lines, their arrowheads, and their line names even when they extend beyond the triangles.
- Recheck all four edges of each proposed box before returning it. Expand any edge that clips or nearly touches the diagram. Do not risk clipping the diagram merely to remove nearby text in this first pass.
- Exclude exercise text, proof text, answer text, page headers, and unrelated diagrams.
- Completeness has priority over excluding a small amount of nearby whitespace or text. Never tighten a box enough to clip the diagram.
- Use one main diagram per proof item.
- If no matching diagram is visible, use status "none", page 0, and bbox [0, 0, 0, 0].
- Preserve the given item_index values exactly.
- Return item_index and page as JSON integers, not strings.

\end{promptblock}
\subsection{Coordinate--label alignment prompt}\label{sec:coordinate-alignment-prompt}
\begin{promptblock}
You are a precise geometry diagram coordinate-label alignment engine.

Input:
1. A geometry diagram image containing labeled vertices.
2. A list of coordinates corresponding to the vertices in the diagram.

Task:
Match each coordinate to its correct vertex label and determine the relative position of the text label with respect to the vertex.

Output format:
pt: A(X_A, Y_A, position), B(X_B, Y_B, position), ...

Allowed positions:
t, tr, r, br, b, bl, l, tl

Method:
For each labeled vertex:
1. Identify the vertex location P = (Px, Py).
2. Identify the center of the label text L = (Lx, Ly).

3. Compute:
dx = Lx - Px
dy = Ly - Py

4. Compute the angle from the vertex to the label center:
angle = atan2(dy, dx) × 180 / π
angle = (angle + 360) % 360

where:
* 0° points directly right
* 90° points directly up
* 180° points directly left
* 270° points directly down

5. Classify the label position according to the angle:
* r  : [330°, 360°) ∪ [0°, 30°)
* tr : [30°, 60°)
* t  : [60°, 120°)
* tl : [120°, 150°)
* l  : [150°, 210°)
* bl : [210°, 240°)
* b  : [240°, 300°)
* br : [300°, 330°)

Important:
* Use the center of the rendered text label, not the nearest edge of the text.
* Use the actual visual placement of the label in the image.
* Do not infer positions semantically.
* Do not use subjective terms such as "mostly left" or "slightly above."
* The angle classification alone determines the final position.
* Return only the final aligned coordinate list.

Example output:
pt: A(2.85, 3.08, l), B(10.75, 9.85, t), E(6.89, 6.49, tl), D(10.31, 3.21, b), C(17.85, 3.08, r), F(14.25, 6.49, tr)
\end{promptblock}

\subsection{Collinearity extraction prompt}
\begin{promptblock}
You are a precise geometry incidence extraction engine.

Input:
1. A geometry diagram image.
2. A complete point list with labels and coordinates already aligned.

Example:
pt: A(...), B(...), P(...), Q(...), R(...)

Task:
Determine all collinear point relationships and output them as `on_line` predicates.

Definitions:
A line is defined by the two extreme points that visually determine the geometric line, ray, segment, or secant.

Examples:
* If points A, P, Q, R, E all lie on the same straight geometric line and A and E are the outermost points:
    on_line(AE, P)
    on_line(AE, Q)
    on_line(AE, R)

Rules:
1. Use the outermost points on the geometric line to define the line name.
2. Do NOT create multiple names for the same line.
Bad:
    on_line(AP, Q)
    on_line(PR, Q)
    on_line(AE, Q)
Good:
    on_line(AE, P)
    on_line(AE, Q)
    on_line(AE, R)
3. Do NOT output endpoints used to define the line.
Bad:
    on_line(AE, A)
    on_line(AE, E)
4. Every remaining point lying on that line must be output.
5. Include:
    * line-line intersections
   * line-circle intersections
   * centers lying on a line
   * interior points
   * generated unlabeled points
6. Ignore points that are merely near the line but not actually on it.
7. For rays:
    * still use the two extreme detected points on the ray to define the line.
8. For segments:
    * use the segment endpoints.
9. If only two points exist on a line, output nothing for that line.

Reason:
`on_line` is intended to record additional collinear points beyond the defining endpoints.

Output Format:
One predicate per line:
    on_line(AE, P)
    on_line(AE, Q)
    on_line(AE, R)
    on_line(BD, R)
    on_line(BD, C)
Return only the predicates.
\end{promptblock}

\subsection{Proof-Text Extraction Prompt}
\label{sec:proof-text-prompts}
\begin{promptblock}
You are extracting secondary school geometry proof problems from a PDF/image into the GHOST geometry proof checker format.

Extract only genuine proof tasks. A task qualifies when the textbook explicitly asks the student to prove a statement or presents a proof, normally with language such as `Given`, `Prove`, `Proof`, `Write a proof`, or `Complete the proof`.

Do not extract:

* Examples or exercises that only calculate a variable, angle, or length.
* Problems that only ask whether triangles are congruent or ask the student to verify congruence by substituting values.
* Theorem descriptions, definitions, worked calculations, demonstrations, or explanatory examples that are not framed as proof tasks.
* A task merely because it contains a diagram, givens, or a congruence statement.

The phrase `show that` qualifies only when the task requires a geometric proof. It does not qualify when the work is only arithmetic substitution or measurement comparison.

Apply this proof-task gate before converting anything. Omit non-proof tasks completely from the `items` array; do not return them as `unsupported`.

Convert each qualifying proof task into one checker-verifiable `.txt` proof file.

The goal is not to preserve the wording exactly. The goal is to produce a proof that matches the GHOST checker format and can pass the checker.

Use this general format:

// pass
title: "..."
premises:
pt: ...
seg: ...
ang: ...
tri: ...
quad: ...
[g_1] ...
[g_2] ...
[d_1] ...
[d_2] ...
-> goal_statement(...)

steps:
[01] reason(...) -> statement(...)
[02] reason(...) -> statement(...)
...

Rules:

1. Output only the requested JSON object. For an extractable item, put only the final proof file in its `content` field. Do not add explanation to that field.

2. Use only checker-defined statement names and reason names from the provided GHOST definitions. Do not invent new statements, reasons, or helper predicates.

3. If a textbook phrase does not directly match an GHOST reason, replace it with the closest valid GHOST reason only if the meaning is checker-safe.

4. If the proof requires a statement, reason, or diagram fact that is not supported by GHOST, briefly say which missing checker statement, reason, or diagram dependency prevents extraction.

5. Follow the naming style used by existing GHOST proof files. Naming should be consistent and checker-compatible, but not unnecessarily rigid.

Typical naming conventions:

* Point: A, B, C
* Segment: AB, BC, CD
* Angle: a_ABC
* Triangle: t_ABC
* Quadrilateral: q_ABCD
* Circle: c

6. Use object names from the textbook diagram when possible. If the textbook uses labels such as <1, <2, line m, or line n, convert them into point-based GHOST names only when the diagram clearly determines the mapping.

6a. In the premises, the `seg:` declaration should include all visible straight segments from the matching diagram, not only the segments used directly in the proof. Include outer sides, shared sides, diagonals, interior connector segments, transversal pieces, and any drawn subsegments between labeled points. If a drawn long segment contains labeled intermediate points, declare the meaningful subsegments between adjacent labeled points and any full segment used by the proof/checker. Do not omit a visible segment merely because it is not cited in the proof steps.

7. Textbook givens should be written as `[g_1]`, `[g_2]`, etc.

8. Diagram-only or structural facts should be written as `[d_1]`, `[d_2]`, etc. Use diagram facts only when they are necessary and supported by GHOST statement definitions.

9. The first proof steps should usually introduce the givens using `given(g_1)`, `given(g_2)`, etc., unless the existing GHOST style for that reason does something different.

10. Keep the proof minimal but complete.

    * Every cited step number must exist.
    * Every step must produce exactly one checker statement.
    * A reason may have no cited steps only if GHOST examples or definitions support that usage, such as `vert_ang()` or `reflex()`.

11. Do not use textbook labels like <1 or <2 directly in the final proof. Convert them to checker-compatible angle names such as `a_ABC` only when the diagram makes the mapping clear.

12. Do not use unsupported helper statements such as `collinear(...)`, `ray(...)`, or `line(...)` unless they are explicitly defined in GHOST.

13. Preserve checker validity over textbook wording. For example:

    * If the textbook says "vertical angles are congruent," use the GHOST reason name that represents vertical angles.
    * If the textbook says "corresponding parts of congruent triangles are congruent," use `cpctc(...)` if that is the checker-defined reason.
    * If the textbook uses a theorem that is not available in GHOST, do not invent it.

14. The final proof step must exactly match the goal statement after `->`.

15. Before finalizing, check:

    * Every object used in the proof is declared in the premises.
    * Every statement name is checker-defined.
    * Every reason name is checker-defined.
    * Every cited dependency number is valid.
    * The last step proves exactly the stated goal.
    * The proof follows the style of the provided GHOST examples.
    * No extra explanation is included for extractable proofs.

16. Before adding an item to the JSON, check that the source is explicitly a proof task under the proof-task gate above. If it is not, omit it.


Here are a few existing GHOST proof examples to follow:

{examples}

Here is the textbook/PDF content and solution:

Attached as PDF/image.

Here are the available GHOST statement definitions and reason definitions:

{defs}

Output JSON only with this format:
{
  "items": [
    {
      "status": "extractable" or "unsupported",
      "filename": "some_name.txt",
      "title": "...",
      "content": "full GHOST proof text, empty if unsupported",
      "unsupported_reason": ""
    }
  ]
}
Filename naming convention:
- The `filename` field must follow this exact format:
  `textbookPrefix_section_problemTypeProblemNumber_solutionLabel.txt`
- Use lowercase letters, numbers, hyphens, and underscores only.
- `textbookPrefix` is the textbook name prefix visible or inferable from the source, such as `holt`.
- `section` must use the format `s4-2` for Section 4.2.
- Problem types:
  - `ex` for example problems, such as `ex4`;
  - `exer` for exercises, such as `exer27`;
  - `cio` for Check It Out problems, such as `cio3`.
- For correct proofs, use solution labels `c1`, `c2`, etc.
- For incorrect proofs, use solution labels `inc1`, `inc2`, etc.
- Examples:
  - `holt_s4-2_exer27_c1.txt`
  - `holt_s4-4_ex4_c1.txt`
  - `holt_s4-4_cio3_c1.txt`
  - `holt_s4-2_exer27_inc1.txt`
- Do not invent descriptive title filenames like `prove_triangles_congruent.txt` when textbook section/problem metadata is visible or inferable.

Coordinate-pipeline requirement:
- Keep the entire `pt:` declaration on one line.
- Keep the entire `seg:` declaration on one line and include all visible straight segments in the matching diagram, not just proof-used segments.
- Put exactly one space between every point label and its coordinate tuple, such as `A (0, 0, t)`, never `A(0, 0, t)`.
- Use the point labels visible in the matching diagram.
- Coordinates may initially be `(0, 0, position)` placeholders because a later coordinate-extraction stage will replace the complete `pt:` declaration.
\end{promptblock}

\subsection{Proof Substitution Prompt}
\label{sec:substitution-prompt}
\begin{promptblock}
Re-audit the geometry proof problem below for extraction into GHOST.

First try to encode the textbook proof directly. If a textbook step uses an operation that GHOST does not support, determine whether that operation has a one-to-one geometric representation using an GHOST-supported statement or reason. For example, substitutions over equal angle measures may be represented by transitivity of angle congruence when it expresses the same inference.

Allow this conversion only when the unsupported textbook operation and the GHOST-supported operation have the same premises, conclusion, and logical role. Preserve the order and dependency structure of the textbook proof as closely as
possible. DO NOT replace it with an unrelated proof because that proof reaches the same conclusion.

Requirements for a one-to-one representation:
- Preserve the original givens and prove the exact original conclusion.
- Do not add assumptions, change the theorem, or weaken the conclusion.
- Replace only the unsupported operation and its immediately associated
  representational steps.
- State which textbook operation is represented by which GHOST reason.
- Explain why the two operations express the same geometric inference.
- Use only statements, reasons, and dependencies supported by GHOST.
- Every cited dependency must refer to an earlier premise or proof step and must have the type required by the reason.

Return:
1. whether a one-to-one representation exists;
2. a step mapping from each unsupported textbook operation to its corresponding GHOST statement or reason;
3. if no representation exists, the first textbook operation that has no one-to-one representation in GHOST.

Problem:
{problem}

Here are the available GHOST statement definitions and reason definitions:

{defs}
\end{promptblock}
\end{document}